\documentclass{llncs}            
\usepackage[T1]{fontenc}
\usepackage{longtable}

\usepackage[letterpaper,margin=1in]{geometry}

\usepackage{newtxtext,newtxmath}
\usepackage{bm}

\usepackage{microtype}

\usepackage[font=normalsize,labelfont=bf,skip=4pt]{caption}

\usepackage{enumitem}
\usepackage{float}
\setlist{nosep,leftmargin=*}

\makeatletter
\renewcommand\section{\@startsection{section}{1}{\z@}%
  {-10\p@ \@plus -2\p@ \@minus -2\p@}{6\p@ \@plus 2\p@}%
  {\normalfont\large\bfseries\boldmath}}
\renewcommand\subsection{\@startsection{subsection}{2}{\z@}%
  {-8\p@ \@plus -2\p@ \@minus -2\p@}{4\p@ \@plus 2\p@}%
  {\normalfont\normalsize\bfseries\boldmath}}
\makeatother

\usepackage{graphicx}
\usepackage{adjustbox}
\usepackage{comment}
\usepackage{xcolor}
\usepackage{multirow}
\usepackage{array}
\usepackage{caption}

\usepackage[linesnumbered,ruled,vlined]{algorithm2e}
\usepackage{booktabs}
\usepackage[normalem]{ulem}       
\usepackage{thmtools, thm-restate}

\makeatletter
\@ifundefined{observation}{%
  \spnewtheorem{observation}{Observation}{\bfseries}{\itshape}}{}
\@ifundefined{invariant}{%
  \spnewtheorem{invariant}{Invariant}{\bfseries}{\itshape}}{}
\makeatother

\providecommand{\explorednonexplored}{\textsc{explored/non-explored}}

\usepackage{hyperref}
\usepackage[capitalise]{cleveref}
\crefname{algocf}{algorithm}{algorithms}
\Crefname{algocf}{Algorithm}{Algorithms}
\Crefname{observation}{Observation}{Observations}
\Crefname{invariant}{Invariant}{Invariants}
\begin{document}
\title{ Maintaining Superbubbles in Growing Pangenome Graphs \\using Incremental DFS }
%
%
\titlerunning{Incremental Superbubbles using Incremental DFS in DAGs}

\author{
  Jaibran Kundjee\inst{1}\thanks{Email: \texttt{jibran105@gmail.com}} \and
  Shahbaz Khan\inst{1}\thanks{Email: \texttt{shahbaz.khan@cs.iitr.ac.in}}
}
\authorrunning{Kundjee and Khan}

\institute{
  Department of Computer Science and Engineering,\\
  Indian Institute of Technology Roorkee, India
}
\maketitle              
\begin{abstract}
Superbubbles are acyclic induced subgraphs of a directed graph having a single entry and exit vertex. These structures have applications in bioinformatics, ranging from error detection to representing variations. They occur naturally in assembly algorithms used for high-throughput sequencing (HTS) either in single genomes or pan-genomes. 
In general, superbubble decomposition~[J.Comput.Biol.18] allows a hierarchical decomposition of a directed graph, which can potentially improve the efficiency for standard graph problems. Superbubbles are an extension of bubbles proposed by Onodera et al.~[WABI13], computing in $O(mn)$ time for a graph $G$ with $n$ vertices and $m$ edges. This was later improved 
[TCBB15,TCS16] to $O(m+n)$ time even for general directed graphs. \\

Recently, the study of pangenomes~[Bioinformatics 20,GenomeBiol.23] has generated interest in dynamic graph algorithms for graph problems relevant for bioinformatics. Given a pangenome graph, incorporating new genomes into the existing pan-genome results in inserting vertices and edges in the pangenome graph representing new variations. Trivially, adding a single edge will result in recomputing all superbubbles from scratch. Hence, for $m$ edge insertions, we require a total $O(m^2)$  time. In addition to single-edge updates, practical applications require considering edge and vertex insertions in batches, which can be trivially solved in $O(mk)$ time for $k$ batches. \\

We present the first incremental algorithm for maintaining superbubbles in directed acyclic graphs in $O(\min\{k,n\}\times m \log \Delta\})$ total time for $m$ edge insertions in $k$ batches. At its core, our algorithm uses an extension of the classical algorithm~[IPL97] to maintain a DFS tree for DAGs under the insertion of edges in $O(mn)$ time. We additionally use insights from its analysis to support the maintenance of data structures required to compute the superbubbles efficiently. We thus present a modified binary search tree, which avoids storing the key values explicitly, which may be of independent interest. We further improve some of these data structures, removing even the requirements of BST. In practice, a hueristic furthur restricts the recomputation of superbubbles to a region an update can effect.\\ 

We also evaluate our algorithms on pangenome graphs sourced from Human Pangenome Reference Consortium: Minigraph-Cactus graphs of releases 1 and 2, and smaller graphs built with minigraph and minichain.
Our approach improves over simple recomputation by $\approx 7\times$ for small ($20K$) and $\approx25\times$ for medium ($2M$) graphs for edge updates. For batch update, the improvement is $\approx8.7\times$ for small graph, $\approx1.85\times$ for medium and $\approx4\times$ for large graphs. Compared to the standard tool as BubbleGun in end to end evaluation, for edge updates our approach improves $\approx649\times$ for small graphs, and for batch updates by $837\times$ for small, $136\times$ for medium, and $303\times$ for large graphs.

\end{abstract}
\newpage
\setcounter{page}{1}
\section{Introduction}
\label{sec:Intro}

\label{sec:Intro}
The representation of genetic variations across a population of species  
motivates the study of Pangenomes~\cite{Andreace2023ComparingMF}.
A pangenome is the collection of genome sequences from multiple individuals of closely related species. In bioinformatics, they are represented as pangenome graphs to efficiently represent complex structural variations which may also be nested. 
Different approaches for building pangenome graphs are presented in~\cite{Eizenga2020,Andreace2023ComparingMF}. Even though the genome graphs are typically bidirected (representing reverse-complement strands such as DNA), they can be simplified by considering equivalent directed graphs~\cite{Dabbaghie2022bubblegun,Garg2018,Shafin2020NanoporeSA}, allowing the use of the vast literature of classical algorithms for directed graphs.

Bubbles are significant structures within these graphs which can potentially represent variations in a pangenome~\cite{Garg2018}, and have module-like features to process them independently~\cite{Patenultrabubbles}. 
Superbubbles are an extension of bubbles that potentially capture nested variations and more complex structures. They are essentially acyclic induced subgraphs of a directed graph having a single entry and exit vertex, such that they are connected to their host graph with only these endpoints. 
Superbubbles were introduced by Onodera et al.~\cite{Onodera2013} originally to aid genome assembly. For a graph having $n$ vertices and $m$ edges they presented an algorithm to compute them in $O(mn)$ time. It was improved by Sung et al.~\cite{sung2015}, who improved the time to $O(m\log m)$. Finally, a linear time algorithm was given by Brankovic et al.~\cite{BRANKOVIC2016374}.
Gartner et al.~\cite{Gartner2018} resolved some issues in~\cite{BRANKOVIC2016374} using an alternate, simpler algorithm which was later shown to outperform the existing algorithms empirically by Gartner et al.~\cite{GartnerS19}. Applications of superbubbles range from multiple whole-genome alignment~\cite{minkin2020scalable}, long read metagenome assembly~\cite{kolmogorov2020metaflye}, assembly of diploid chromosomes~\cite{rautiainen2023telomere}, etc. Further, an extension of superbubbles called Ultrabubbles was proposed for bidirected graphs by Paten et al.~\cite {Patenultrabubbles}, which was later shown to be computable in linear time~\cite{SenaPMCRCSHT26,SchmidtHMPST26,ZisisS26,harviainen2026orienting}. Later, various other similar structures for bidirected graphs were introduced, including bibubbles~\cite{LiMF24}, flubbles~\cite{abs-2410-20932}, bundles~\cite{RosenEP17}, and panbubbles~\cite{bhat2025billi}.

Given the size of pangenome graphs, superbubbles are able to represent more complex variations and also allow efficient computation by using their module-like features, similar to bubbles. Whenever a new genome is added to the pangenome graphs, it is inefficient to rebuild all the data structures from scratch because of their extensive size. Similarly, a genome may need to be removed from the pangenome due to sequencing contamination or erroneous assembly, where again rebuilding from scratch would be inefficient. Hence, it is desirable to update such graph data structures based on updates to pangenome graphs. Such graph algorithms that maintain data structures (or properties) of graphs undergoing updates are called dynamic graph algorithms. Recent results have shown a growing interest in dynamic algorithms for pangenomes~\cite{btaa640,Andreace2023ComparingMF}. 

The theory of dynamic graph algorithms has evolved over the past $\approx$40 years, where most fundamental graph problems are studied in this model, including shortest path~\cite{10.1145/1039488.1039492shotrestpath,doi:10.1137/090776573shortestpath}, connectivity~\cite{10.1145/265910.265914connectivity,10.1145/320211.320215connectivity,10.1145/502090.502095connectivity}, reachability~\cite{doi:10.1137/060650271reachability}, depth-first search~\cite{Franciosa1997,Baswana2017dfs}, breadth-first search~\cite{EvenS81}, etc. These algorithms deal with updates in the form of insertion or deletion of edges or vertices. The algorithms that can handle only insertion updates (also called incremental) or only deletion updates (also called decremental), are called partially dynamic. If the algorithm handles both incremental and decremental updates, it is called fully dynamic. For bioinformatics applications, particularly dealing with pangenomes, the most interesting model of dynamic graph algorithms is the incremental model, which allows new variations of the genome to be added to the pangenome. Further, as described previously, the decremental model would also be useful for removing erroneous assembly or sequencing contamination, though it is relatively less interesting.

The second release of the Human Pangenome Reference Consortium (HPRC) is about five times larger than the first~\cite{liao2023draft}.
The addition of a new reference genome in the pangenome results in new variations, which are represented by the addition of edges and vertices in the pangenome graph~\cite{Denti2025}. 
Popular tools such as minigraph~\cite{li2020design} maintains the pangenome graph by adding genomes one by one. A genome changes a few superbubbles leaving most untouched, representing the variant sites it introduces and those it merges into larger and more complex sites. Considering the updates per edge/vertex instead of per genome gives further fine-grained history identifying the individual impact. 
Trivially, a complete recomputation of superbubbles from scratch after an edge or batch update (representing entire genome) in these pangenome graphs. We present an incremental algorithm for maintaining superbubbles under the insertion of individual edges (or vertices) and batch updates to avoid this trivial recomputation. 
The static algorithm for computing superbubbles in a DAG requires topological order, which can be easily computed using DFS. At its core, our algorithm uses insights from the classical incremental DFS algorithm~\cite{Franciosa1997} for DAGs, which improves the update time from trivial $O(m+n)$ to amortized $O(n)$. We derive further insights from this algorithm to design our algorithm.

Note that our algorithm does not extend to decremental or fully dynamic case due to the limitations of the dynamic DFS. Similarly, we work on DAGs and not the commonly used  directed or bidirected graphs. Notably,  MiniGraph~\cite{li2020design} also incrementally builds pangenomes, where most internal graphs are DAGs. The above research directions pose interesting open problems that are beyond the scope of this paper.

\subsection{Related Work}
BubbleGun~\cite{Dabbaghie2022bubblegun} is a fast and general-purpose tool for detecting bubbles and superbubbles in genome graphs. It also identifies sequences of linearly connected structures known as bubble chains. BubbleFinder~\cite{bubblefinder2025} is another recent tool for detecting Ultrabubble, Snarls and Superbubbles in linear time.
Other popular tools include VG toolkit’s snarl detection method~\cite{Garrison2018}, which can also be used to augment new vertices and edges~\cite{Denti2025}. Colored superbubble models (cSupB)~\cite{Guo2021csuperbubble} manage graph complexity and organize haplotype sequences across species or populations.

Dynamic graph algorithms have been extensively studied for various graph problems including Depth First Search.
The first non-trivial dynamic algorithm for maintaining DFS trees was designed for DAGs by Franciosa et al.~\cite{Franciosa1997}, taking $O(mn)$ total time for insertion of $m$ edges. Baswana et al.~\cite{10.1007/978-3-662-48054-0_9decremntalDFSDAG} presented a decremental algorithm for maintaining a DFS tree in a DAG in expected $O(mn\log n)$ total time for deletion of $m$ edges. 
Notably, the incremental DFS algorithm for DAG by Franciosa et al.~\cite{Franciosa1997} also maintains its topological order. Although there are faster incremental algorithms for maintaining the topological order~\cite{Bender2009,Bender2015,Bernstein2018,Bhattacharya2020}, they are not usable for computing superbubbles. This is because superbubbles require topological order with some additional properties, which are naturally satisfied when computed via DFS trees, but may not be true otherwise.
For undirected graphs, better dynamic DFS algorithms exist in the incremental setting, requiring total $O(n^2)$ time~\cite{Baswana2017dfs}, and fully dynamic setting requiring $O(\sqrt{mn}~poly\log n)$ update time~\cite{BaswanaCC019}. Notably, in practice~\cite{BaswanaG018} the incremental DFS algorithms~\cite{Franciosa1997,Baswana2017dfs} performed far superior than their theoretical bounds.

\subsection{Our Result}
In this paper, we present the first algorithm to maintain Superbubbles in a dynamic setting, which is motivated by its applications in Pangenomes. We also evaluate our algorithms on real graphs sourced from Human Haplotype assemblies (HPRC) using various approaches, resulting in small ($20K$ nodes), medium ($2M$ nodes and $89$ haplotypes) and large ($3M$ nodes and $463$ haplotypes) graphs. Superbubbles can be computed from scratch in $O(m+n)$ time. The algorithm has 3 fundamental phases: (a) computing recursive topological order, (b) computing internal data structures, and (c) computing superbubbles. The first two phases require $O(m+n)$ time, while the third requires $O(n)$ time. 

\noindent
Our results can be summarized as follows:

\begin{enumerate}
    \item \textbf{Incremental Superbubbles Algorithm}. Using the static algorithm, Superbubbles can be recomputed from scratch after each update, requiring $O(m^2)$ time to process $m$ edge updates or $k$ batches. We improve it as follows:

\begin{restatable}[Incremental Superbubbles]{theorem}{incSB}
\label{thm:main}
Given a directed acyclic graph on $n$ vertices with maximum degree $\Delta$, its Superbubbles can be maintained under the insertion of 
$m$ edges in total $O(mn\log \Delta)$ time.
\end{restatable}

\begin{remark}
 The phases are improved as follows: (a) Using the incremental DFS algorithm for DAG~\cite{Franciosa1997}, which also maintains its recursive topological order. (b) Deeper insights of the above algorithm, which are exploited using a modified BST that maintains keys implicitly. Further insights removed the requirement of using a BST for its second data structure. (c) In practice, a heuristic restricts the computation of superbubbles to the affected region.

\end{remark}

\begin{restatable}[Batch Incremental Superbubbles]{theorem}{incSBbatch}
\label{thm:mainBatch}
Given a DAG on $n$ vertices with maximum degree $\Delta$, its Superbubbles can be maintained under insertion of $k$ batches of total $m$ edges in total $O(\min\{k,n\}\times m\log \Delta)$ time.
\end{restatable}

\begin{remark}
    The batch strategy of maintaining topological order was given by Pearce and Kelly~\cite{PearceKelly2010Batch}. We extended it for incremental DFS~\cite{Franciosa1997} maintaining a recursive topological order to improve the first phase. 
    \end{remark}

\item \textbf{Evaluation on real data for edge updates.} 
This evaluation was over small and medium graphs due to $48hr$ instance limit. 
In the first phase, our approach improved the state of the art by $\approx70\times$ for small and $\approx15K\times$ for medium graphs. Two parts of the second phase were improved by $\approx5\times$ and $\approx25\times$ for small, and $\approx5K\times$ and $\approx30K\times$ for medium graphs. The third and most dominant phase was improved by $\approx3\times$ for small and $\approx7\times$ for medium graphs. Overall, the total time
was improved by $\approx7\times$ for small and $\approx25\times$ for medium graphs. Comparing with the standard tool BubbleGun~\cite{Dabbaghie2022bubblegun} in end to end evaluation for small graphs, our approach improved by $\approx649\times$ compared to $\approx98\times$ of previous state-of-the-art.


\item \textbf{Evaluation on real data for batch updates.} 
In the first phase, our approach improved the state of the art by $\approx45\times$ for small, $\approx5\times$ for medium and $\approx6\times$ for large graphs. Two parts of the second phase were improved by $\approx5\times$ and $\approx54\times$ for small, $\approx2\times$ and $\approx7\times$ for medium, and $\approx4\times$ and $\approx17\times$ for large graphs. The third and most dominant phase was improved by $\approx15\times$ for small, $1.3\times$ for medium, and $\approx4\times$ for large graphs. Overall, the total time
was improved by $\approx8.7\times$ for small,  $1.85\times$ for medium, and $\approx4\times$ for large graphs. Comparing with the standard tool BubbleGun~\cite{Dabbaghie2022bubblegun} in end to end evaluation, our approach improved by $837\times$ for small, $136\times$ for medium and $303\times$ for large, compared to $95\times$ for small, $136\times$ for medium, and $84\times$ for large graphs of the previous state-of-the-art.

\end{enumerate}

\newpage

\section{Preliminaries}
\label{sec:prelims}
Consider a directed acyclic graph $G=(V,E)$ with $n=|V|$ vertices, $m=|E|$ edges. We maintain a unique source $s^*$ and a unique sink $t^*$\footnote{For multiple sources (or sinks), add a source $s^*$ (or sink $t^*$) with edges to (or from) all sources (or sinks).} for the DAG, thus $m\geq n-1$.  The degree of a vertex $v$ or the number of incoming and outgoing neighbours, is represented by $deg(v)$. Also, $\Delta$ represents the maximum degree, i.e.,  $\Delta=\max_v\{deg(v)\}$. We shall assume that all references to a binary search tree (BST) refer to a balanced BST~\cite{bayer1977symmetricRedBlack,CameronAVL}.
A subgraph $G'=(V',E')$ of $G$ is the subgraph of $G$ induces on $V' \subset V$ such that $E'= E\cap \{V'\times V'\}$.

\subsection{Superbubbles}
\begin{definition}[Superbubble~\cite{Onodera2013}]   
For a directed graph $G$, an ordered pair of distinct vertices $<s,t>$ represents a subgraph called \textit{Superbubble}, if it satisfies following  properties
\begin{enumerate}
    \item \textbf{Reachability}: $t$ is reachable from $s$ in $G$.
    \item \textbf{Matching}: The set of vertices reachable from $s$ without $t$ as an intermediate vertex, matches the set of vertices that reaches $t$ without $s$ as an intermediate vertex.
    
    \item\textbf{Acyclicity}: Subgraph induced on vertices in $<s,t>$ is acyclic.
    \item \textbf{Minimality}: No vertex $s`\in$ vertices of $<s,t>$ except $s$, satisfies the above conditions for $<{s`},t>$.
\end{enumerate}
where $s$ and $t$ are called as the \textit{entry} and \textit{exit} of $<s,t>$, and remaining vertices of $<s,t>$ are its \textit{interior vertices}.
\end{definition}

The \textit{minimality} ensures that no two superbubbles can have the same entry $s$. This limits the number of superbubbles to $O(n)$ due to distinct entry vertices. We further call a subgraph $<s,t>$ a superbubbloid~\cite{Gartner2018} if it satisfies the conditions of \textit{reachability}, \textit{matching}, and \textit{acyclicity}. Note that every superbubble is a superbubbloid but not vice-versa. In \Cref{fig:Recursive and Non-Recursive Topological Orders} (a)  $<1,8>$ and $<2,5>$ are the only superbubbles.

\subsection{Recursive Topological Order}
\label{sec:recTopO}
\begin{figure}
    \centering
\includegraphics[scale=0.3]{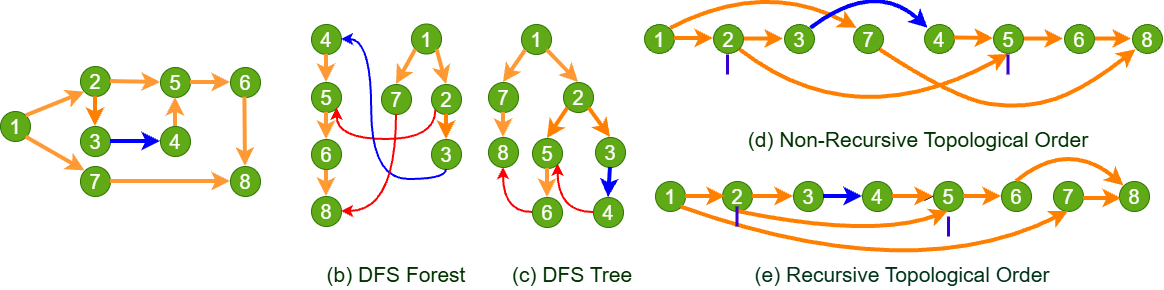}
    \caption{The difference between a Non-Recursive and Recursive topological order for a directed acyclic graph.}
    \label{fig:Recursive and Non-Recursive Topological Orders}
\end{figure}

The topological order $\tau:V\rightarrow [n]$ of a DAG $G=(V,E)$, is an ordering of vertices from $1$ to $n$ where $\tau(u)<\tau(v)$ for every edge $(u,v)\in E$.
The two classical algorithms known for computing topological order are by Tarjan ~\cite{Tarjan76} (using reverse post order traversal of a DFS tree) and Kahn~\cite{Kahn62}. The topological order computed using a DFS tree is called a recursive topological order as it satisfies some additional properties. Consider \Cref{fig:Recursive and Non-Recursive Topological Orders}, a DFS traversal from the source $1$ will always result in $2$ finishing immediately after $3,4,5$. This is not true for Kahn's algorithm as $7$ may be placed anywhere in this sequence. The recursive topological order thus has the following property for a superbubble.

\begin{lemma}[Contiguous topological order~\cite{BRANKOVIC2016374}]
    The vertices of a superbubble $<s,t>$ occur contiguously in a recursive topological order $\tau$ in the range $[\tau(s),\tau(t)]$.
\end{lemma}

Note that even non-recursive topological order (\Cref{fig:Recursive and Non-Recursive Topological Orders}~(d)) can be made using reverse post order traversal DFS forest (\Cref{fig:Recursive and Non-Recursive Topological Orders}~(b)). In the incremental setting, the actual graph (excluding $s^*,t^*$) may have multiple sources (e.g. $1,4$ in \Cref{fig:Recursive and Non-Recursive Topological Orders} (a) excluding $(3,4)$), resulting in a DFS forest. In such a case, the above property is true only when the roots of every tree in the DFS forest have no incoming neighbour. Hence, before inserting $(3,4)$, \Cref{fig:Recursive and Non-Recursive Topological Orders}~(b) results in a valid recursive topological order \Cref{fig:Recursive and Non-Recursive Topological Orders}~(d). However, after inserting $(3,4)$ \Cref{fig:Recursive and Non-Recursive Topological Orders} (b) is still a valid DFS forest, but results in a non-recursive topological order, while \Cref{fig:Recursive and Non-Recursive Topological Orders} (c) results in a recursive topological order \Cref{fig:Recursive and Non-Recursive Topological Orders}~(e).

\section{State of the art}
\subsection{Static Superbubble Algorithm~\cite{Gartner2018}} 
The algorithm first computes the recursive topological order in $O(m)$ time. Then for each $v\in V$, it computes

\begin{itemize}
    \item $\min_i(v):$ The incoming neighbour of $v$ with the minimum topological order.        \item $\max_o(v):$ The outgoing neighbour of $v$ with the maximum topological order.
\end{itemize}

By visiting the neighbours of each vertex $v\in V$,  $\min_i(v)$ and $\max_o(v)$ can be computed in overall $O(m)$ time. Using these data structures, the superbubbles can be computed by a linear scan of vertices in the topological order. This subroutine computes superbubbles in $O(n)$ time, requiring total $O(m)$ time to compute the superbubbles for DAGs. 
For the sake of completeness, we have added a brief description of the algorithm and the subroutine in \Cref{apn:staticAlgorithm}.

\begin{restatable}[Superbubble subroutine] 
{theorem}{staticSB}
\label{theorem:staticalgorithm}
    Given a DAG $G(V,E)$ having $n$ vertices along with its recursive topological order and $\max_o[v],\min_i[v]$ for each $v\in V$, its superbubbles can be computed in $O(n)$ time.
\end{restatable}

\subsection{Incremental DFS algorithm for DAGs~\cite{Franciosa1997}}
Franciosa et al.~\cite{Franciosa1997} showed the following result for maintaining DFS of a DAG in the incremental setting. For the sake of completeness, we have added a detailed description of the algorithm in~\Cref{apn:incDFS}. 
\begin{restatable}[Incremental DFS in DAG~\cite{Franciosa1997}]
{theorem}{incdfsThm}
\label{theorem:incDFS}
    Given a DAG $G$ having $n$ vertices, its topological order can be maintained in total $O(mn)$ update time under the insertion of $m$ edges.
\end{restatable}

\begin{figure}[h]
    \centering
\includegraphics[scale=0.33]{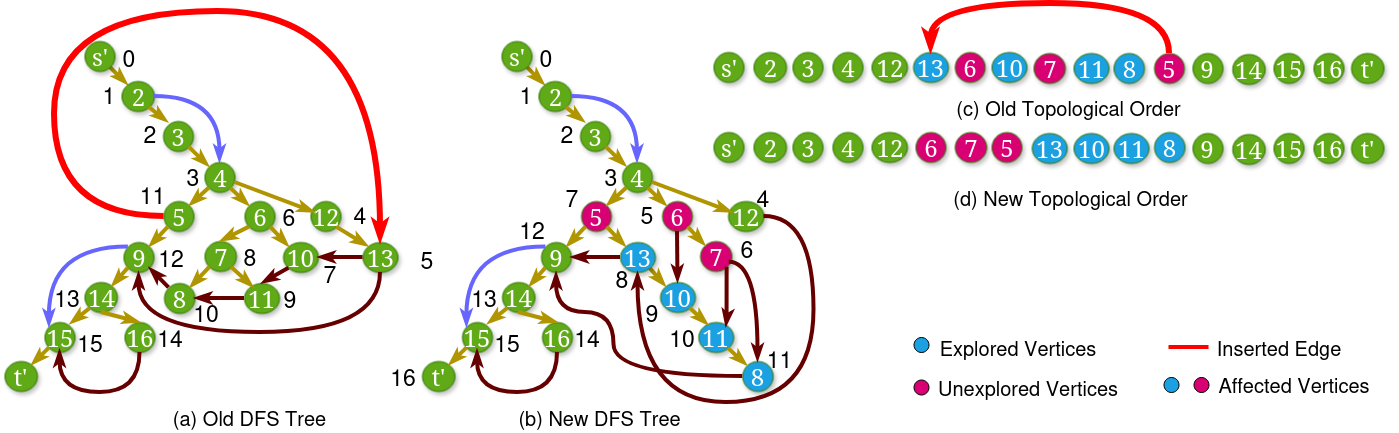}
    \caption{Incremental DFS algorithm on insertion of $(5,11)$, having affected vertices (red+blue) as $\{5,6,7,8,10,11,13\}$ among which only $\{8,10,11,13\}$ are explored (blue) and rest are unexplored.}
    \label{fig:IncrementalDFSTree}
\end{figure}

Consider a DFS tree $T$ computed on the graph $G$ and the corresponding recursive topological order $\tau$. On the insertion of an edge $(5,13)$ (see~\Cref{fig:IncrementalDFSTree}), the algorithm performs a \textit{partial DFS traversal} of the graph starting from $13$, only among the vertices $v$ having $\tau(13)\leq \tau(v)\leq \tau(5)$, which are called the \textit{affected} vertices. However, among these vertices, only a subset of vertices are actually visited and have their neighbours \textit{explored} (shown in blue), and the rest are \textit{unexplored} (shown in red). In addition to $O(n)$ work during an insertion, the main cost is the partial DFS on the explored vertices, i.e., $deg(v)$ for each explored vertex $v$. Note that the explored vertices are reachable from at least one new vertex ($5$), from which they were previously unreachable. This can happen $O(n)$ times per vertex during the incremental algorithm, requiring a total of $O(mn)$ time. This observation serves as the basis for their amortized analysis.

\begin{restatable}[Reachability Argument]
{observation}{reachArg}
\label{obs:reachArg}
During the incremental DFS algorithm, each vertex $v$ can be explored $O(n)$ times, requiring $O(deg(v))$ time whenever explored, and hence taking total $O(mn)$ time.
\end{restatable}

\section{New Results on Incremental DFS algorithm}

In the paper, we derive some additional properties of the incremental DFS algorithm that shall be used by our algorithm. Consider \Cref{fig:IncrementalDFSTree}, after the DFS tree is updated on insertion of $(5,3)$, the topological order of only the affected vertices (including red explored and blue unexplored) is updated. Note that the positions of the unexplored vertices remain the same, and thus their relative topological ordering. 
Moreover, the explored vertices visited during the partial DFS traversal will hang as a subtree from the edge $(5,13)$, getting the highest topological order (lowest post order) among the affected vertices. 
Thus, we have the following properties (see \Cref{apn:incDFS} for proof).

\begin{restatable}[Explored and Unexplored vertices]
{lemma}{explorednonexplored}
\label{lem:exploredNonexplored}
During insertion of an edge in incremental DFS algorithm in DAG, the explored and unexplored vertices have the following properties:
\begin{enumerate}
    \item[(a)] The relative topological order of any two unexplored vertices remains same after the update.        \item[(b)] The topological order of explored vertices becomes the largest among all the affected vertices.
\label{lem:relativeTO}
\end{enumerate}
\end{restatable}

When edges are inserted in $k=o(n)$ batches, trivial recomputation in $O(mk)$ time outperforms the $O(mn)$ algorithm. 
Pearce and Kelly~\cite{PearceKelly2010Batch} presented an incremental topological order algorithm for batch updates requiring $O(m\times \min\{k,n\})$ time, which can be extended to maintain the DFS tree (or forest)   
(see~\Cref{apn:incDFSB} for details).

\begin{theorem}[Batch Incremental DFS~\cite{PearceKelly2010Batch}]
\label{thm:dfsBatch}
Given a directed acyclic graph on $n$ vertices, its DFS forest and topological order can be maintained under the insertion of $k$ batches of total 
$m$ edges in total $O(m\times \min\{k,n\})$ time.
\end{theorem}

\begin{remark}
The topological order maintained by the above algorithms may not be recursive. Recall that recursive topological order for $G$ (ignoring $s^*$) requires every root of the DFS forest to have no incoming neighbour (\Cref{sec:recTopO}). This is not guaranteed by the above algorithms, so we additionally rebuild the DFS forest from such roots whenever the property is violated. Since it is required once for each vertex or batch, we require an additional $O(m\times \min\{k,n\})$ time.
\end{remark}

\section{Incremental  Superbubble Algorithm for DAGs}

Recall that static algorithm performs the following three steps for computing the superbubbles of a DAG. 
\begin{enumerate}
    \item Compute the \textit{topological order} using the DFS algorithm in $O(m)$ time. 
    \item For each vertex $v\in V$, compute $\min_i(v)$ and $\max_o(v)$, in total $O(m)$ time.
    \item Compute superbubbles using the \textit{superbubble subroutine} 
    in $O(n)$ time. 
\end{enumerate}

We first describe our incremental algorithm for edge updates which shall be later extended for batch updates. The incremental DFS algorithm can be used to maintain the DFS tree and hence the recursive topological order in total $O(mn)$ time for $m$ edge insertions. After completing the second step, we can simply use the superbubble subroutine (\Cref{theorem:staticalgorithm}) to compute the superbubbles in $O(n)$ time for each edge insertion, requiring a total of $O(mn)$ time. Thus, we are only required to perform the second step efficiently which trivially requires $O(m^2)$ time. 

Consider the insertion of an edge $(u, v)$. Recall that incremental DFS updates the recursive topological order $\tau$, which in turn impacts the data structures $\min_i[\cdot]$ and $\max_o[\cdot]$. For all the \textit{affected} vertices, the $\tau$ values change; however, only for the \textit{explored} vertices, the reachability changes (see \Cref{obs:reachArg}). 
Thus, while a vertex can be \textit{explored} only $O(n)$ times during the algorithm, it can be \textit{affected} $O(m)$ times. Hence, processing all neighbours of \textit{explored} vertices takes $O(mn)$ time, while that of affected vertices takes $O(m^2)$ time.
Thus, for maintaining $\min_i[\cdot]$ and $\max_o[\cdot]$, we can afford to update these values only for the neighbours of explored vertices. By leveraging the new observation of incremental DFS (\Cref{lem:exploredNonexplored} (a)) we note that the relative $\tau$ order of unexplored vertices remains unchanged. Hence, we aim to design a data structure that preserves this property and avoids unnecessary updates for unexplored vertices. Further, for $\max_o[\cdot]$ we can even avoid maintaining any additional data structure by leveraging \Cref{lem:exploredNonexplored} (b). The property ensures that if $\max_o[v]$ for any vertex $v$ is updated, it can only be among the explored vertices.

\subsubsection{Modified BST.}
We thus use a modified balanced binary search tree (BST) that stores node labels as keys rather than $\tau$ values. This approach allows us to maintain structural correctness with respect to dynamically changing $\tau$ values without directly changing all the key values, as long as their relative order remains the same (see~\Cref{apn:ds} for details). 

We essentially define a comparator function that compares the vertex labels using the current $\tau$ values. This function shall be used for all the operations of insertion, deletion, and search. Note that in order for this modified BST to operate correctly, we need to ensure the following invariant:
\begin{invariant}
    The inorder traversal of the modified BST should always be in increasing order of current $\tau$.
    \label{inv:BST}
\end{invariant}
We thus maintain a modified BST for each vertex $v\in V$,  corresponding to its incoming neighbours in $G$, to maintain $\min_i[v]$ efficiently. As noted earlier, maintaining $\max_o[v]$ is even simpler and doesn't even require the modified BST.

\subsubsection{Algorithm.}
We now summarize our algorithm (for formal details see \Cref{apn:algo}).
For each $v\in V$, we maintain a modified BST of incoming neighbours $in_\tau[v]$. 
We also explicitly maintain $\min_i[v]$ and $\max_o[v]$.

\begin{algorithm}
\caption{$IncrementalSuperbubble(G):$ 
Maintain a list of all superbubbles of the DAG $G(V,E)$ under the insertion of edges.}
\label{algo:incrementalAlgorithm}
\begin{multicols}{2}

\textbf{Preprocess$(G)$:}\\
$\tau \gets
DFS(G)$\;
Initialize $\min_i[\cdot], \max_o[\cdot]$ using $\tau$\;
\lForAll{$(u,v) \in E$}{
        $in_\tau[v].add(u)$
    }
\BlankLine
\BlankLine
\BlankLine
\textbf{Insert$(u,v)$:}\\
$\min_i[v]=\min\{\min_i[v],\tau(u)\}$\;
$\max_o[u]=\max\{\max_o[u],\tau(v)\}$\;
$in_\tau[v].add(u)$\;
\BlankLine
\BlankLine
$\{\cal E,\tau'\}\gets $IncrementalDFS$(u,v)$\;

\columnbreak
\ForAll{$x\in \cal E$}{   
   \lForAll{edges $(x,y)\in E$}{
       $in_\tau[y]$.delete$(x)$
   }
}
Update $\tau$ using $\tau'$\;

\ForAll{$x\in \cal E$}{   
   \ForAll{edges $(x,y)\in E$}{
       $in_\tau[y]$.add$(x)$\;
       $\min_i[y]\gets$ Minimum in $in_\tau[y]$\;
   }
   
   \ForAll{edges $(y,x)\in E$}{
       $\max_o[y]\gets \max\{\max_o[y],\tau(x)$\}\;
   }
}
   ComputeSB(G,$\tau$,$\max_o[\cdot]$,$\min_i[\cdot]$);
   \end{multicols}
\end{algorithm}

\begin{figure}
    \centering
\includegraphics[scale=0.35]{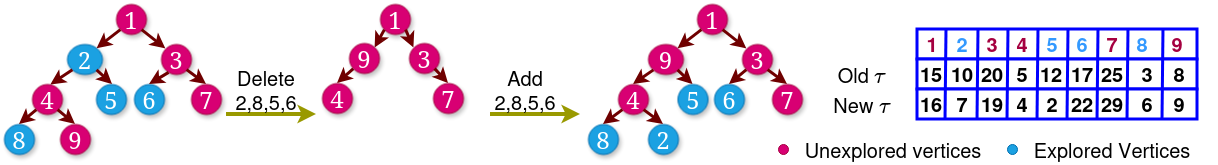}
    \caption{Deleting explored vertices using old topological order and reinserting using the new topological order in BST.}
    \label{fig:BinarySearchTree}
\end{figure}

During preprocessing we initialize the data structures $\tau,\min_i[\cdot],\max_o[\cdot]$ and $in_\tau[\cdot]$. On insertion of an edge $(u,v)$, we first update $\min_i[v],\max_o[u],in_\tau[v]$. Thereafter, we perform the incremental DFS, which returns a list $\cal E$ of explored vertices and the required updates $\tau'$ to $\tau$. Then for each explored vertex $x$, we remove $x$ from $in_\tau[y]$ of its every out-neighbour $y$. Note that \Cref{inv:BST} is currently maintained since the value of $\tau$ has not been updated. Then we update $\tau$ using $\tau'$, which again maintains \Cref{inv:BST} due to \Cref{lem:exploredNonexplored} (a). Then, for each explored vertex $x$, using the updated $\tau$ we reinsert $x$ to $in_\tau[y]$ of its every out-neighbour $y$ (see \Cref{fig:BinarySearchTree}), and update $\min_i[y]$. Now, for the in-neighbours $y$ of $x$, if $\max_o[y]$ was not in the affected vertices, it does not change. If $\max_o[y]$ was in the affected vertices, but $y$ had no explored out-neighbour, it does not change. Otherwise,  $\max_o[y]$ is updated to one of its explored out-neighbours, which are evaluated.
The correctness follows from \Cref{inv:BST} and that of Incremental DFS, and Superbubble subroutines.

Initializing $\tau,\min_i[\cdot],\max_o[\cdot]$ takes $O(m)$ time, while $in_\tau[\cdot]$ takes $O(m\log \Delta)$ time due to $O(m)$ BST operations as $\Delta$ is the maximum degree. Now, for an edge update, the incremental DFS (\Cref{theorem:incDFS}) and superbubble subroutine (\Cref{theorem:staticalgorithm}) after each update, take a total of $O(mn)$ time. Updating $in_\tau[\cdot]$ takes $O(\log \Delta)$ time per operation, which are $O(mn)$ since each explored vertex is processed $O(n)$ times (\Cref{obs:reachArg}), taking total $O(mn\log \Delta)$ time.

\incSB*

\begin{remark}
The $O(mn\log \Delta)$ incremental algorithm significantly improves the trivial recomputation after every edge update in $O(m^2)$ time. 
The state-of-the-art algorithm for maintaining recursive topological order takes $O(mn)$ time, which becomes a bottleneck for improving the incremental superbubble algorithm further.
\end{remark}

\subsubsection*{Batch Updates.}
Using the incremental DFS algorithm for batches in our incremental superbubble algorithm improves the required sum of neighbours of explored vertices from $O(mn)$ to $O(\min\{mn,mk\})$. Again, processing using modified BST requires an added $O(\log \Delta)$ factor. Further, using the superbubble subroutine after each batch update requires $O(kn)$ time. Thus, we get the following algorithm for incremental superbubbles under batch updates.

\incSBbatch*

\begin{remark}
In case an inserted edge $(u,v)$ is incident on a new vertex ($u$ or $v$) or vertices (both $u$ and $v$), it is connected to $s^*$ and/or $t^*$ to maintain unique source and sink. If $u$ or both $u,v$ are new, it can be added as rightmost child of $s^*$, increasing $\tau$ for each vertex. Else, for only new $v$, $v$ can be added as rightmost child of $u$, increasing $\tau$ of vertices after $u$ in  $\tau$. Updating $\min_i[\cdot], \max_o[\cdot],in_{\tau}[\cdot]$ can be performed in $O(\Delta)$. Thereafter, superbubbles can be computed using the subrouting, maintaining the same bounds for total time required. 
\end{remark}

\newpage

\section{Empirical Analysis}
We now describe the experimental evaluation of our algorithm. 
We consider two types of dynamic updates, namely (a) \textit{Edge update}, where superbubbles are maintained under edge insertions (on possibly new vertices), and (b) \textit{Batch update}, where superbubbles are maintained under batches of edge insertions (on possibly new vertices) each representing a haplotype (or genome). As described earlier (see \Cref{sec:Intro}), both the updates are motivated from practical applications. 


\subsubsection{Algorithms.}
We evaluate the following algorithms for computing \texttt{Superbubbles}:
\begin{enumerate}
\item  \texttt{Simple}. The state-of-the-art algorithm~\cite{GartnerS19} to compute superbubbles on a static graph\footnote{The empirical evaluation of all the existing algorithms~\cite{GartnerS19} suggests this as the state-of-the-art in practice.}. 
For $m$ edge (or $k$ batch) updates, the algorithm computes the superbubbles from scratch after each update in total $O(m^2)$ (or $O(mk)$) time. 

\item \texttt{ImpDFS}. The first step of our approach, which maintains the topological order using the incremental DFS~\cite{Franciosa1997}, but computes the internal data structures and superbubbles from scratch, has the same time complexity as \texttt{Simple}.
\item \texttt{ImpDS}. The second step of our approach, that additionally maintains internal data structures incrementally, computing superbubbles from scratch. For $m$ edge (or $k$ batch) updates, it takes $O(mn\log \Delta)$  (or $O(\min\{n,k\}\times m\log \Delta)$) time. For the detailed impact of each approach to improve the internal data structures, see \Cref{apn:ExpDS}.    
\item \texttt{ImpSB}. The final step of our approach, which additionally maintains the superbubbles incrementally using a \textit{heuristic} exploiting the decomposition properties of a superbubble, though having the same time complexity as \texttt{ImpDS}.\\  Superbubbles connect the internal vertices with the main graph only through its entry and exit, forming a hierarchical decomposition of the graph as superbubbles may be nested. An edge update within a superbubble $\langle s,t\rangle$ does not affect the graph (and hence superbubbles) outside $\langle s,t\rangle$. Hence, for an edge update, the heuristic computes and rebuilds the smallest superbubble enclosing the edge using the superbubble subroutine, leaving the outer superbubbles untouched.
\end{enumerate}

\subsubsection{Evaluation Metrics.}
Since all the algorithms compute the superbubbles completely, the only metrics for evaluating them are time and memory. To highlight the significance of our approach, we distinguish between the time required for the different stages of the superbubble evaluation: Init (time to initialize data structures), DFS, TopO (topological order), MinI ($\min_i[\cdot]$), MaxO ($\max_o[\cdot]$), and SB (Superbubbles). 


\subsubsection{Environment Details.}
All algorithms were executed on a computational server running Ubuntu 24.04.3 LTS (x86\_64). The machine was equipped with an AMD Ryzen 9 7950X3D CPU (16 cores, 32 threads, up to 5.76 GHz) and 128 GB RAM. All algorithms were implemented in C++ and compiled using g++ 13.3.0 with the -O3 optimization flag. 

\begin{table}
\centering
\setlength{\tabcolsep}{8pt}
\begin{adjustbox}{max width=\linewidth}
\begin{tabular}{|l|c|c|c|c|c||c|c|c|c|c||c|}
\hline
 & \multicolumn{5}{c||}{\textbf{Small}} & \multicolumn{5}{c||}{\textbf{Medium}} & \multicolumn{1}{c|}{\textbf{Large}} \\
\hline
\textbf{Dataset} & \textbf{chr11} & \textbf{chr17} & \textbf{chr18} & \textbf{chr22} & \textbf{chrX} & \textbf{chr11} & \textbf{chr17} & \textbf{chr18} & \textbf{chr22} & \textbf{chrX} & \textbf{chr22 v2} \\
\hline
\textbf{Haplotypes} & 421 & 227 & 235 & 108 & 165 & 89 & 89 & 89 & 89 & 89 & 463 \\
\hline
\textbf{Total Nodes} & 21638 & 17487 & 16070 & 20194 & 22933 & 3533539 & 2326681 & 2151612 & 1273074 & 3059196 & 3085648 \\
\hline
\textbf{Total Edges} & 27928 & 21733 & 20997 & 23944 & 31613 & 4886127 & 3238824 & 2975588 & 1768676 & 4268172 & 4672416 \\
\hline
\textbf{Max degree} & 9 & 8 & 9 & 9 & 11 & 38 & 37 & 35 & 37 & 34 & 54 \\
\hline
\end{tabular}
\end{adjustbox}
\caption{Number of haplotypes (batches) and final graph size (nodes, and edges) and maximum degrees for each dataset. 
}
\label{tab:datasets}
\end{table}

\subsubsection{Datasets.}
We consider the following datasets (see \Cref{tab:datasets}) for our evaluation (see~\Cref{apn:Datasets} for details).
\begin{enumerate}
    \item \textbf{Small.} Graphs constructed from minigraph~\cite{li2020design} and minichian~\cite{haplotypeaware} small engough for every algorithm and external tools. From all the assemblies sourced from HPRC, only those chromosomes were kept having $>100$ haplotypes to see the impact on both edge and batch update algorithms. Five chromosomes were kept.

\item 
\textbf{Medium and Large.} Same five chromosomes from published HPRC release1, and $chr22$ sourced from published HPRC release2, since it was smallest among five.
 
\end{enumerate}

\textbf{Experimental Framework.}
Experimental pipeline that generates Graphs, converts them into DAG with less than $1\%$ loss, and then evaluates edge and batch update algorithms and external tools such as BubbleGun and Bubblefinder for comparison. See appendix \Cref{apn:Datasets} for more details.

\newpage



\begin{figure}
    \centering
\includegraphics[scale=0.5]{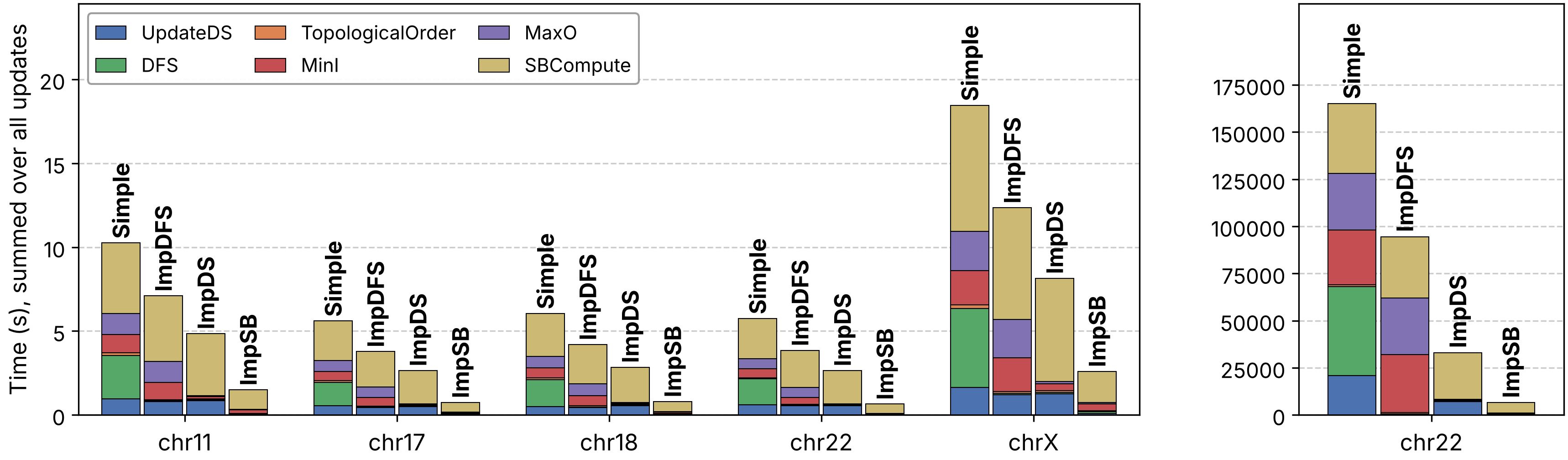}
    \caption{
    Time required by different components of superbubble computation algorithms for edge updates.}
    \label{fig:edgUpdComp}
\end{figure}

\subsection{Results for edge updates}
We first evaluate our algorithms in the edge update model limiting the evaluation on the small data sets one medium dataset due to $48$hrs limit per execution. We compute the time required by the different components of the superbubble computation algorithms (see \Cref{fig:edgUpdComp}). The summarized tables for the small datasets are shown in \Cref{tab:total_summaryES}. Our detailed evaluation on all datasets are deferred to \Cref{tab:full_time_edge} in \Cref{apn:plots}.

As expected, the time required for computing DFS decreases significantly for \texttt{ImpDFS} ($70\times$), \texttt{ImpDS} ($62\times$), and \texttt{ImpSB} ($66\times$) as compared to \texttt{Simple} over all the datasets. The difference in speedup of \texttt{ImpDFS} and \texttt{ImpDS} can be attributed to extra data collected during DFS for performing DS updates efficiently. The difference in speedup of \texttt{ImpDS} and \texttt{ImpSB} is verified to be due to more efficient caching given the reduced total time per update. The above reasons explain the trend for TopO as well.
Similarly, the improvement for \texttt{ImpDS} for MinI ($5.6\times$) and MaxO ($25\times$) can be explained since only explored vertices are processed, where the former has an added complexity of BST. For completeness, we have a detailed evaluation of the impact of these improvements in \Cref{obs:ds} in \Cref{apn:ExpDS}, which shows that using regular BST explicitly storing topological orders would instead require $3\times$ more time. However, despite the static DFS, $\min_i$ and $\max_o$ require $O(m^2)$ total time, it has a smaller impact on the total time of \texttt{Simple} algorithm than Superbubble subroutine requiring $O(mn)$ time. This can be attributed to the simplicity of the DFS, MinI and MaxO computation as compared to the superbubble subroutine. Further, the graphs are fairly sparse, leading to a limited impact of $O(mn)$ as compared to $O(n^2)$. This is further illustrated by the lesser time required by $\min_i$ and $\max_o$ compared to the relatively complex DFS. 
As a result, the impact of the superbubble heuristic is most significant having  reducing both Init and SB for \texttt{ImpSB}. This is because of the relatively complex data structures which instead of being re-initialized are simply modified using the superbubble heuristic. Thus, overall \texttt{ImpDFS} has a speedup of $1.47\times$ over \texttt{Simple}, which is increased to $2.17\times$ for \texttt{ImpDS} ($1.47\times$ over \texttt{ImpDFS}), while that of \texttt{ImpSB} is $7.2\times$ ($3.3\times$ over \texttt{ImpDS}).
As a result, despite significant improvements in DFS, MinI and MaxO both theoretically and practically, the overall speed up is dominated by SB.
Notably, this is consistent across datasets, showing very little variation in the speedups.

\begin{table}[hb]
\centering
\begin{adjustbox}{max width=\linewidth}
\begin{tabular}{|l|c|c|c|c|c|c||c|c|c|c|c||c|}
\hline
 & \multicolumn{6}{c||}{\textbf{Component}} & \multicolumn{5}{c||}{\textbf{Dataset}} & \\
\cline{2-12}
\textbf{Algorithm} & \textbf{Init} & \textbf{DFS} & \textbf{TopO} & \textbf{MinI} & \textbf{MaxO} & \textbf{SB} & \textbf{chr11} & \textbf{chr17} & \textbf{chr18} & \textbf{chr22} & \textbf{chrX} & \textbf{Total} \\
\hline\hline
\texttt{Simple} & 4.2371 & 11.9382 & 0.5870 & 4.8518 & 5.5017 & 18.9538 & 10.2885 & 5.5867 & 6.0345 & 5.7467 & 18.4135 & 46.0699 \\
\hline
\texttt{ImpDFS} & 3.5137 & 0.1687 & 0.2476 & 4.7923 & 5.4370 & 17.2016 & 7.0927 & 3.8256 & 4.2218 & 3.8741 & 12.3473 & 31.3616 \\
Speedup & 1.21 & 70.78 & 2.37 & 1.01 & 1.01 & 1.10 & 1.45 & 1.46 & 1.43 & 1.48 & 1.49 & 1.47 \\
\hline
\texttt{ImpDS} & 3.6511 & 0.1922 & 0.2717 & 0.8656 & 0.2131 & 15.9980 & 4.8673 & 2.6425 & 2.8484 & 2.6769 & 8.1637 & 21.1989 \\
Speedup & 1.16 & 62.12 & 2.16 & 5.60 & 25.81 & 1.18 & 2.11 & 2.11 & 2.12 & 2.15 & 2.26 & 2.17 \\
\hline
\texttt{ImpSB} & 0.0678 & 0.1810 & 0.2660 & 0.8553 & 0.2090 & 4.8132 & 1.5410 & 0.7559 & 0.8293 & 0.6689 & 2.6053 & 6.4005 \\
Speedup & 62.45 & 65.96 & 2.21 & 5.67 & 26.33 & 3.94 & 6.68 & 7.39 & 7.28 & 8.59 & 7.07 & 7.20 \\
\hline
\end{tabular}
\end{adjustbox}
\caption{Total time (s) for each algorithm divided by component/dataset for edge updates on small datasets.}
\label{tab:total_summaryES}
\end{table}

The speedups for medium graph chr22 (see \Cref{tab:full_time_edge} in \Cref{apn:plots}) are much better as compared to small graphs. \texttt{Simple} is improved by \texttt{ImpDFS} ($1.74\times$), \texttt{ImpDS} ($5.05\times$) and \texttt{ImpSB} ($25.35\times$). This is due to significantly improved corresponding speedups of DFS ($15104\times$), MinI ($5073\times$), MaxO ($29972\times$) and SB ($6.30\times$). Again the higher impact of SB, results is more modest speedup of \texttt{ImpSB} as compared to that of DFS, MinI, and MaxO.

\newpage

The \texttt{IncDFS} shows significant impact on DFS compared to \texttt{Simple} despite the relatively small ratio of $m$ and $n$ in theory. Similarly, the impact in MinI and MaxO is larger than the ratio of $m$ and $n\log \Delta$. 
Recomputing DFS from scratch processes each edge, while incremental DFS processes only the edges of the explored vertices. See \Cref{tab:edge_processed_edge} showing these ratios explaining the relative performance of DFS, MinI and MaxO. The ratio of static recomputation over edges of explored vertices explains the superior impact of the incremental DFS algorithm. Similarly, the ratio of edges of explored vertices over affected vertices explains the superior impact on MinI. Notably, for MaxO the impact is much larger than the speed up which can be attributed to additional cost of visiting all vertices in \texttt{Simple}.

\begin{table}[ht]
\centering
\resizebox{\textwidth}{!}{%
\begin{tabular}{|l|c|c|c|c|c|c||c|c|c|c|c|c||c|}
\hline
 & \multicolumn{6}{c||}{\textbf{Small}} & \multicolumn{6}{c||}{\textbf{Medium}} & \multicolumn{1}{c|}{\textbf{Large}} \\
\hline
\textbf{Dataset} & \textbf{chr11} & \textbf{chr17} & \textbf{chr18} & \textbf{chr22} & \textbf{chrX} & \textbf{Total} & \textbf{chr11} & \textbf{chr17} & \textbf{chr18} & \textbf{chr22} & \textbf{chrX} & \textbf{Total} & \textbf{chr22 v2} \\
\hline
Explored & 4.01M & 1.42M & 1.85M & 340{,}363 & 8.87M & 16.49M & 25.60M & 24.35M & 8.74M & 18.38M & 38.64M & 115.71M & 267.43M \\
\hline
Affected & 22.63M & 17.83M & 37.32M & 5.55M & 61.69M & 145.03M & 1693.95B & 730.54B & 601.59B & 238.38B & 1128.65B & 4393.11B & 25.67B \\
Ratio & 5.64 & 12.59 & 20.17 & 16.30 & 6.96 & 8.80 & 66{,}166 & 30{,}001 & 68{,}816 & 12{,}972 & 29{,}211 & 37{,}967 & 95.98 \\
\hline
Static ($\sum$ E) & 494.18M & 278.51M & 287.80M & 290.96M & 776.16M & 2.13B & 16677.52B & 7489.85B & 6310.25B & 2230.65B & 12910.68B & 45618.95B & 17631.25B \\
Ratio & 123.15 & 196.60 & 155.55 & 854.85 & 87.52 & 129.04 & 651{,}422 & 307{,}583 & 721{,}824 & 121{,}386 & 334{,}143 & 394{,}255 & 65{,}929 \\
\hline
\end{tabular}%
}
\caption{Total edges processed visiting explored, affected, and all vertices, for edge update models. 
}
\label{tab:edge_processed_edge}
\end{table}


For the sake of completeness, we also compare our approach with that of the existing state-of-the-art tool, namely, BubbleGun~\cite{Dabbaghie2022bubblegun} and BubbleFinder~\cite{bubblefinder2025} in \Cref{tab:tools_edge}. However, since we use a different experimental framework, we compare the total time across the entire pipeline, though removing the computation of individual component times. Note that it is an unfair comparison because BubbleGun is implemented in Python whereas our algorithms and BubbleFinder are implemented in C++, but we have added it nevertheless. The speedup of \texttt{Simple} over BubbleFinder can be attributed to I/O time for reprocessing of the entire graph by BubbleFinder, as compared to incremental edge updates in \texttt{Simple}. The relative ratios of our algorithms also change due to the common overhead of the end-to-end pipeline.

\begin{table}[ht]
\centering
\begin{adjustbox}{max width=\linewidth}
\begin{tabular}{|l|c||c|c||c|c||c|c||c|c||c|c|}
\hline
 & \texttt{BubbleGun} & \multicolumn{2}{c||}{\texttt{BubbleFinder}} & \multicolumn{2}{c||}{\texttt{Simple}} & \multicolumn{2}{c||}{\texttt{ImpDFS}} & \multicolumn{2}{c||}{\texttt{ImpDS}} & \multicolumn{2}{c|}{\texttt{ImpSB}} \\
\cline{2-12}
\textbf{Dataset} & \textbf{Time} & \textbf{Time} & \textbf{Speedup} & \textbf{Time} & \textbf{Speedup} & \textbf{Time} & \textbf{Speedup} & \textbf{Time} & \textbf{Speedup} & \textbf{Time} & \textbf{Speedup} \\
\hline\hline
\textbf{chr11} & 2106.42 & 1836.70 & 1.15 & 20.00 & 105.30 & 14.71 & 143.18 & 8.37 & 251.81 & 3.13 & 672.51 \\
\hline
\textbf{chr17} & 1025.92 & 968.83 & 1.06 & 10.79 & 95.07 & 7.58 & 135.39 & 4.12 & 249.27 & 1.59 & 646.71 \\
\hline
\textbf{chr18} & 1144.23 & 1080.15 & 1.06 & 11.93 & 95.89 & 8.35 & 137.05 & 4.88 & 234.38 & 1.84 & 622.57 \\
\hline
\textbf{chr22} & 835.76 & 768.70 & 1.09 & 11.54 & 72.42 & 8.74 & 95.58 & 4.67 & 178.98 & 1.46 & 571.33 \\
\hline
\textbf{chrX} & 3387.90 & 2887.52 & 1.17 & 32.69 & 103.65 & 23.79 & 142.41 & 13.90 & 243.73 & 5.09 & 665.84 \\
\hline\hline
\textbf{Total} & 8500.23 & 7541.90 & 1.13 & 86.96 & 97.75 & 63.17 & 134.56 & 35.93 & 236.56 & 13.11 & 648.51 \\
\hline
\end{tabular}
\end{adjustbox}
\caption{Comparison of total time (s) of the external tools and our algorithms in edge updates on the small datasets.}
\label{tab:tools_edge}
\end{table}

We thus summarize our observations as follows:

\begin{observation}
    We infer the following from empirical analysis for edge updates for small (S) and medium (M) datasets:
    \begin{enumerate}
        \item \texttt{ImpDFS} improves the DFS compute time significantly (S $70\times$, M $15K\times$) over the \texttt{Simple} algorithm.
        \item \texttt{ImpDS} improves the MinI (S $5\times$, M $5K\times$) and MaxO (S $25\times$, M $30K\times$) over the \texttt{Simple} algorithm.
        \item \texttt{ImpSB} improves the SB (S $3\times$, M $6\times$) over the \texttt{Simple} algorithm, though having the most impact.
        \item Overall \texttt{Simple} is improved by \texttt{ImpDFS} (S $1.47\times$, M $1.74\times$), \texttt{ImpDS} (S $2.17\times$, M $5.05\times$),  \texttt{ImpSB} (S $7.2\times$, M $25.35\times$).
        
        \item \texttt{Simple} and  \texttt{ImpSB} improves \texttt{BubbleGun} by $97.75\times$ and $648.51\times$ respectively, in end to end evaluation.
    \end{enumerate}
\end{observation}

\begin{remark}
    We also compare the memory required by our algorithm within the framework (\Cref{tab:memory_edge}) and end-to-end (\Cref{tab:memory_tools_edge}) in \Cref{apn:plots}. \texttt{ImpSB} takes $\approx 1.4\times$ more memory than \texttt{Simple}, while $10\times$ less memory than BubbleGun.
\end{remark}

\begin{remark}
    A trivial improvement to \texttt{Simple} is to not update MinI and MaxO completely if the topological order has not changed. Similarly, to not recompute SB if bthe oth topological order  and MinI, MaxO have not changed. On, evaluation we found that such cases are $<1\%$ (see \Cref{apn:noChange}).
\end{remark}

\newpage

\begin{table}[ht]
\centering
\begin{adjustbox}{max width=\linewidth}
\begin{tabular}{|l|c|c|c|c|c|c||c|c|c|c|c||c|}
\hline
 & \multicolumn{6}{c||}{\textbf{Component}} & \multicolumn{5}{c||}{\textbf{Dataset}} & \\
\cline{2-12}
\textbf{Algorithm} & \textbf{Init} & \textbf{DFS} & \textbf{TopO} & \textbf{MinI} & \textbf{MaxO} & \textbf{SB} & \textbf{chr11} & \textbf{chr17} & \textbf{chr18} & \textbf{chr22} & \textbf{chrX} & \textbf{Total} \\
\hline\hline
\texttt{Simple} & 0.1358 & 0.3512 & 0.0138 & 0.1407 & 0.1571 & 0.4434 & 0.4788 & 0.2044 & 0.2102 & 0.1185 & 0.2302 & 1.2421 \\
\hline
\texttt{ImpDFS} & 0.1468 & 0.0079 & 0.0165 & 0.1296 & 0.1505 & 0.3931 & 0.3158 & 0.1369 & 0.1416 & 0.0796 & 0.1705 & 0.8444 \\
Speedup & 0.93 & 44.66 & 0.84 & 1.09 & 1.04 & 1.13 & 1.52 & 1.49 & 1.48 & 1.49 & 1.35 & 1.47 \\
\hline
\texttt{ImpDS} & 0.1557 & 0.0111 & 0.0172 & 0.0258 & 0.0029 & 0.3834 & 0.2167 & 0.0949 & 0.0938 & 0.0625 & 0.1284 & 0.5962 \\
Speedup & 0.87 & 31.65 & 0.80 & 5.45 & 54.96 & 1.16 & 2.21 & 2.15 & 2.24 & 1.90 & 1.79 & 2.08 \\
\hline
\texttt{ImpSB} & 0.0710 & 0.0064 & 0.0157 & 0.0173 & 0.0015 & 0.0300 & 0.0357 & 0.0187 & 0.0207 & 0.0186 & 0.0485 & 0.1422 \\
Speedup & 1.91 & 54.67 & 0.88 & 8.11 & 105.45 & 14.79 & 13.43 & 10.91 & 10.16 & 6.36 & 4.75 & 8.74 \\
\hline
\end{tabular}
\end{adjustbox}
\caption{Total time (s) for each algorithm divided by component/dataset for batch updates on small datasets.}
\label{tab:total_summaryBS}
\end{table}

\subsection{Results for batch updates}

\begin{figure}[hb]
    \centering
\includegraphics[scale=0.5]{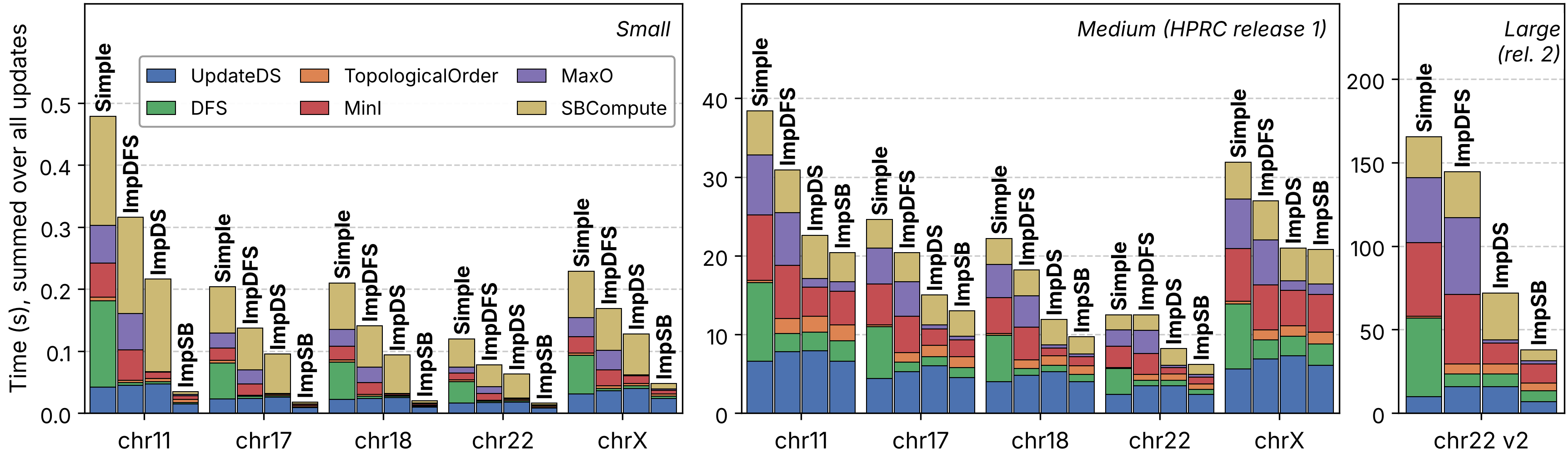}
    \caption{
    Time required by different components of superbubble computation algorithms for batch updates.}
    \label{fig:Component Breakdown for batch algorithms}
\end{figure}

Next, we evaluate the algorithms in the batch update model on small, medium, and large datasets. We compute the time required by different components of the superbubble computation algorithms (see \Cref{fig:Component Breakdown for batch algorithms}). The summarized tables for small, medium, and large datasets are shown in~\Cref{tab:total_summaryBS,tab:total_summaryBM,tab:total_summaryBL}. Our detailed evaluation on all datasets is deferred to~\Cref{tab:full_time_batch} in~\Cref{apn:plots}.

As expected, for small datasets the time required for computing DFS decreases for \texttt{ImpDFS ($44\times$)}, \texttt{ImpDS ($31\times$)} and \texttt{ImpSB ($54\times$)} as compared to \texttt{Simple}. The difference in timings between \texttt{ImpDFS} and \texttt{ImpDS} is similar to the edge update model. The difference between \texttt{ImpDS} and \texttt{ImpSB} is again a verified cache effect. As for TopO, all algorithms are slower than \texttt{Simple} because we process the edges incident to new vertices separately, which requires extra data structures and computation. 

Also, the improvements of \texttt{ImpDS} for MinI ($5\times$) and MaxO ($54\times$) have the same reason as in the edge update model. However, the Superbubble subroutine being dominant in small graphs can be attributed to its complex data structures compared to DFS, MinI, and MaxO. Further, the graphs are fairly sparse, leading to minimal impact of $O(mk)$ as compared to $O(nk)$. As a result, the impact of the superbubble heuristic for small graphs is significant, reducing both Init and SB for \texttt{ImpSB}. This is because of the data structures used in the superbubble subroutine, which are being re-initialized in \texttt{Simple,ImpDFS,ImpDS} are simply updated when required in \texttt{ImpSB}. Thus, overall \texttt{ImpDFS} has a speedup of $1.47\times$ over \texttt{Simple}, which is increased to $2.08\times$ for \texttt{ImpDS} ($1.41\times$ over \texttt{ImpDFS}), while that of \texttt{ImpSB} is $8.74\times$ ($4.19\times$ over \texttt{ImpDS}). As a result, although DFS, MinI, and MaxO show significant improvements, the overall speedup is dominated by \texttt{SB}. Notably, this is consistent across datasets, showing very little variation in the speedups. The superior improvement due to incremental DFS and efficient update of DS can again be verified in \Cref{tab:edge_processed_batch}. \\

\begin{table}[ht] 
\centering
\resizebox{\textwidth}{!}{%
\begin{tabular}{|l|c|c|c|c|c|c||c|c|c|c|c|c||c|}
\hline
 & \multicolumn{6}{c||}{\textbf{Small}} & \multicolumn{6}{c||}{\textbf{Medium}} & \multicolumn{1}{c|}{\textbf{Large}} \\
\hline
\textbf{Dataset} & \textbf{chr11} & \textbf{chr17} & \textbf{chr18} & \textbf{chr22} & \textbf{chrX} & \textbf{Total} & \textbf{chr11} & \textbf{chr17} & \textbf{chr18} & \textbf{chr22} & \textbf{chrX} & \textbf{Total} & \textbf{chr22 v2} \\
\hline
Explored & 160{,}488 & 15{,}593 & 19{,}709 & 54{,}803 & 155{,}183 & 405{,}776 & 46.17M & 25.08M & 14.99M & 15.80M & 54.81M & 156.85M & 131.16M \\
\hline
Affected & 281{,}457 & 110{,}598 & 180{,}948 & 277{,}724 & 376{,}006 & 1.23M & 677.17M & 469.26M & 369.89M & 222.46M & 471.47M & 2.21B & 2.26B \\
Ratio & 1.75 & 7.09 & 9.18 & 5.07 & 2.42 & 3.02 & 14.67 & 18.71 & 24.67 & 14.08 & 8.60 & 14.09 & 17.27 \\
\hline
Static ($\sum$ E) & 18.27M & 7.95M & 7.68M & 4.52M & 7.52M & 45.95M & 610.16M & 399.21M & 371.54M & 214.44M & 518.95M & 2.11B & 2.89B \\
Ratio & 113.86 & 509.75 & 389.67 & 82.55 & 48.45 & 113.23 & 13.22 & 15.92 & 24.78 & 13.57 & 9.47 & 13.48 & 22.05 \\
\hline
\end{tabular}%
}
\caption{Total edges processed visiting explored, affected, and all vertices, for batch update models. 
}
\label{tab:edge_processed_batch}
\end{table}

\begin{table}[ht]
\centering
\begin{adjustbox}{max width=\linewidth}
\begin{tabular}{|l|c|c|c|c|c|c||c|c|c|c|c||c|}
\hline
 & \multicolumn{6}{c||}{\textbf{Component}} & \multicolumn{5}{c||}{\textbf{Dataset}} & \\
\cline{2-12}
\textbf{Algorithm} & \textbf{Init} & \textbf{DFS} & \textbf{TopO} & \textbf{MinI} & \textbf{MaxO} & \textbf{SB} & \textbf{chr11} & \textbf{chr17} & \textbf{chr18} & \textbf{chr22} & \textbf{chrX} & \textbf{Total} \\
\hline\hline
\texttt{Simple} & 23.0229 & 34.3160 & 0.9632 & 27.6312 & 24.5101 & 19.2371 & 38.4120 & 24.6370 & 22.1873 & 12.4596 & 31.9846 & 129.6805 \\
\hline
\texttt{ImpDFS} & 28.3360 & 7.3532 & 6.1946 & 24.0289 & 23.7001 & 19.1043 & 30.9153 & 20.3709 & 18.1683 & 12.4520 & 26.8106 & 108.7170 \\
Speedup & 0.81 & 4.67 & 0.16 & 1.15 & 1.03 & 1.01 & 1.24 & 1.21 & 1.22 & 1.00 & 1.19 & 1.19 \\
\hline
\texttt{ImpDS} & 29.6133 & 7.8438 & 6.5282 & 12.6464 & 3.1342 & 19.2699 & 22.6089 & 14.9626 & 11.9503 & 8.1216 & 21.3926 & 79.0359 \\
Speedup & 0.78 & 4.37 & 0.15 & 2.18 & 7.82 & 1.00 & 1.70 & 1.65 & 1.86 & 1.53 & 1.50 & 1.64 \\
\hline
\texttt{ImpSB} & 23.5206 & 8.2480 & 6.4020 & 13.5416 & 3.4618 & 14.9252 & 20.4297 & 12.9749 & 9.6686 & 6.2151 & 20.8110 & 70.0994 \\
Speedup & 0.98 & 4.16 & 0.15 & 2.04 & 7.08 & 1.29 & 1.88 & 1.90 & 2.29 & 2.00 & 1.54 & 1.85 \\
\hline
\end{tabular}
\end{adjustbox}
\caption{Total time (s) for each algorithm divided by component/dataset for batch updates on medium datasets.}
\label{tab:total_summaryBM}
\end{table}

For medium datasets, the speedup for computing DFS in \texttt{ImpDFS, ImpDS, ImpSB} over \texttt{Simple} is around $4.5\times$. The small differences in timing for incremental algorithms are because the cache effect is reduced due to the graph size. Notably, the speedup of DFS in medium is moderate compared to small graphs. This is because, in small graphs, many batches contain no edges that trigger changes in the DFS tree, whereas in medium graphs, there are no such batches. The speedup can also be explained by~\Cref{tab:edge_processed_batch} as DFS only traverses explored vertices in incremental algorithms, and \texttt{Simple} traverses all the edges in one batch. As for TopO, it has the same reason for losing to \texttt{Simple} as in small graphs. Further,  \Cref{tab:edge_processed_batch} shows that the number of affected vertices is higher than the number of edges processed by \texttt{Simple} because of making topological order recursive (recall the definition in \Cref{sec:recTopO}). The speedup of \texttt{ImpDS} for MinI ($2.18\times$) and MaxO ($7.82\times$) is again moderate compared to small graphs due to the same reason as DFS. \texttt{ImpSB} has a speedup of $1.29\times$ because it touches almost all the graph. Despite the significant speedup for DFS, MinI and MaxO, which are dominant parts in the computation, the overall speedup for \texttt{ImpDFS ($1.19\times$)}, \texttt{ImpDS ($1.64\times$)} and \texttt{ImpSB ($1.85\times$)} is low because of the larger impact of SB. 
For large dataset~\cref{tab:total_summaryBL}, the improvement is again significant over \texttt{Simple}  for \texttt{ImpDFS ($6.33\times$)} \texttt{ImpDS ($5.8\times$)} and \texttt{ImpSB ($3.77\times$)}. The trend here largely remains the same, except for a larger number of batches than for medium graphs.

\begin{table}[h]
\centering
\begin{adjustbox}{max width=\linewidth}
\begin{tabular}{|l|c|c|c|c|c|c||c|}
\hline
 & \multicolumn{6}{c||}{\textbf{Component}} & \\
\cline{2-7}
\textbf{Algorithm} & \textbf{Init} & \textbf{DFS} & \textbf{TopO} & \textbf{MinI} & \textbf{MaxO} & \textbf{SB} & \textbf{Total} \\
\hline\hline
\texttt{Simple} & 10.1753 & 46.8064 & 1.1698 & 43.5894 & 39.3704 & 24.4849 & 165.5963 \\
\hline
\texttt{ImpDFS} & 16.1143 & 7.3966 & 5.9716 & 41.1831 & 45.7720 & 28.1192 & 144.5569 \\
Speedup & 0.63 & 6.33 & 0.20 & 1.06 & 0.86 & 0.87 & 1.15 \\
\hline
\texttt{ImpDS} & 16.3238 & 7.5496 & 5.8792 & 12.0560 & 2.3301 & 27.6171 & 71.7558 \\
Speedup & 0.62 & 6.20 & 0.20 & 3.62 & 16.90 & 0.89 & 2.31 \\
\hline
\texttt{ImpSB} & 7.1959 & 6.6553 & 4.4540 & 11.2380 & 2.1434 & 6.4878 & 38.1742 \\
Speedup & 1.41 & 7.03 & 0.26 & 3.88 & 18.37 & 3.77 & 4.34 \\
\hline
\end{tabular}
\end{adjustbox}
\caption{Total time (s) for each algorithm divided by component for batch updates on the large dataset (chr22 v2).}
\label{tab:total_summaryBL}
\end{table}

Like the edge update case, we also compare our approach with existing state-of-the-art tools, namely, BubbleGun~\cite{Dabbaghie2022bubblegun} and BubbleFinder~\cite{bubblefinder2025} in~\Cref{tab:tools_batch}. The variation in speedups can again be attributed to the number of batches in each dataset, as a smaller number of batches limits the applicability of the dynamic algorithms over simple recomputation. The relative memory required by each algorithm is shown in~\ref{tab:memory_batch} and~\ref{tab:memory_tools_batch} in~\Cref{apn:plots}.  We thus observe the following:

 \begin{table}[ht]
\centering
\begin{adjustbox}{max width=\linewidth}
\begin{tabular}{|l|c|c|c|c|c|c||c|c|c|c|c|c||c|}
\hline
 & \multicolumn{6}{c||}{\textbf{Small}} & \multicolumn{6}{c||}{\textbf{Medium}} & \multicolumn{1}{c|}{\textbf{Large}} \\
\hline
\textbf{Dataset} & \textbf{chr11} & \textbf{chr17} & \textbf{chr18} & \textbf{chr22} & \textbf{chrX} & \textbf{Total} & \textbf{chr11} & \textbf{chr17} & \textbf{chr18} & \textbf{chr22} & \textbf{chrX} & \textbf{Total} & \textbf{chr22 v2} \\
\hline\hline
\texttt{BubbleGun} & 88.34 & 33.50 & 34.53 & 14.89 & 35.60 & 206.86 & 3346.52 & 2404.52 & 2279.16 & 1071.81 & 2994.77 & 12096.78 & 12964.02 \\
\hline
\texttt{BubbleFinder} & 67.76 & 28.16 & 28.14 & 12.25 & 26.26 & 162.57 & 1517.30 & 1017.45 & 931.54 & 402.66 & 1291.02 & 5159.97 & 4594.93 \\
Speedup & 1.30 & 1.19 & 1.23 & 1.22 & 1.36 & 1.27 & 2.21 & 2.36 & 2.45 & 2.66 & 2.32 & 2.34 & 2.82 \\
\hline
\texttt{Simple} & 0.83 & 0.35 & 0.35 & 0.22 & 0.41 & 2.17 & 44.74 & 29.20 & 26.52 & 15.04 & 37.70 & 153.20 & 153.96 \\
Speedup & 105.95 & 96.79 & 97.86 & 66.65 & 86.80 & 95.49 & 74.80 & 82.34 & 85.95 & 71.27 & 79.43 & 78.96 & 84.21 \\
\hline
\texttt{ImpDFS} & 0.32 & 0.14 & 0.14 & 0.08 & 0.17 & 0.84 & 30.92 & 20.37 & 18.17 & 12.45 & 26.81 & 108.72 & 144.56 \\
Speedup & 279.77 & 244.70 & 243.82 & 187.09 & 208.80 & 244.99 & 108.25 & 118.04 & 125.45 & 86.08 & 111.70 & 111.27 & 89.68 \\
\hline
\texttt{ImpDS} & 0.23 & 0.11 & 0.11 & 0.08 & 0.14 & 0.67 & 29.22 & 17.66 & 15.05 & 8.75 & 26.62 & 97.28 & 64.77 \\
Speedup & 385.69 & 304.57 & 320.43 & 182.04 & 259.96 & 310.81 & 114.54 & 136.17 & 151.47 & 122.54 & 112.51 & 124.34 & 200.16 \\
\hline
\texttt{ImpSB} & 0.06 & 0.04 & 0.04 & 0.04 & 0.07 & 0.25 & 26.68 & 16.30 & 13.03 & 7.94 & 25.19 & 89.15 & 42.78 \\
Speedup & 1492.69 & 867.87 & 891.43 & 357.72 & 517.37 & 837.64 & 125.41 & 147.52 & 174.94 & 134.92 & 118.88 & 135.69 & 303.06 \\
\hline
\end{tabular}
\end{adjustbox}
\caption{The external tools and our algorithms comparison in the batch update model.}
\label{tab:tools_batch}
\end{table}

\begin{observation}
    We infer the following from  analysis for batch updates for small (S), medium (M) and large (L) datasets:
    \begin{enumerate}
        \item \texttt{ImpDFS} improves the DFS compute time significantly (S $44.66\times$, M $4.67\times$, L $6.33\times$) over \texttt{Simple}.
        \item \texttt{ImpDS} improves the MinI (S $5.45\times$, M $2.18\times$, L $3.62\times$) and MaxO (S $54\times$, M $7.82\times$, L $16.9\times$) over \texttt{Simple}.
        \item \texttt{ImpSB} improves the SB (S $14.79\times$, M $1.29\times$, L $3.77\times$) over \texttt{Simple}.
        \item Overall \texttt{Simple} is improved by \texttt{ImpDFS} (S $1.47\times$, M $1.19\times$, L $1.15\times$), \texttt{ImpDS} (S $2.08\times$, M $1.64\times$, L $2.31\times$), and \texttt{ImpSB} (S $8.74 \times$, M $1.85\times$, L $4.34\times $).
        
        \item \texttt{Simple} (S $95\times$, M $79\times$, L $84\times$) and  \texttt{ImpSB} (S $837\times$, M $136\times$, L $303\times$) improves \texttt{BubbleGun}, in end to end evaluation.
    \end{enumerate}
\end{observation}

\newpage

\begin{figure}[h]
    \centering
\includegraphics[scale=0.4]{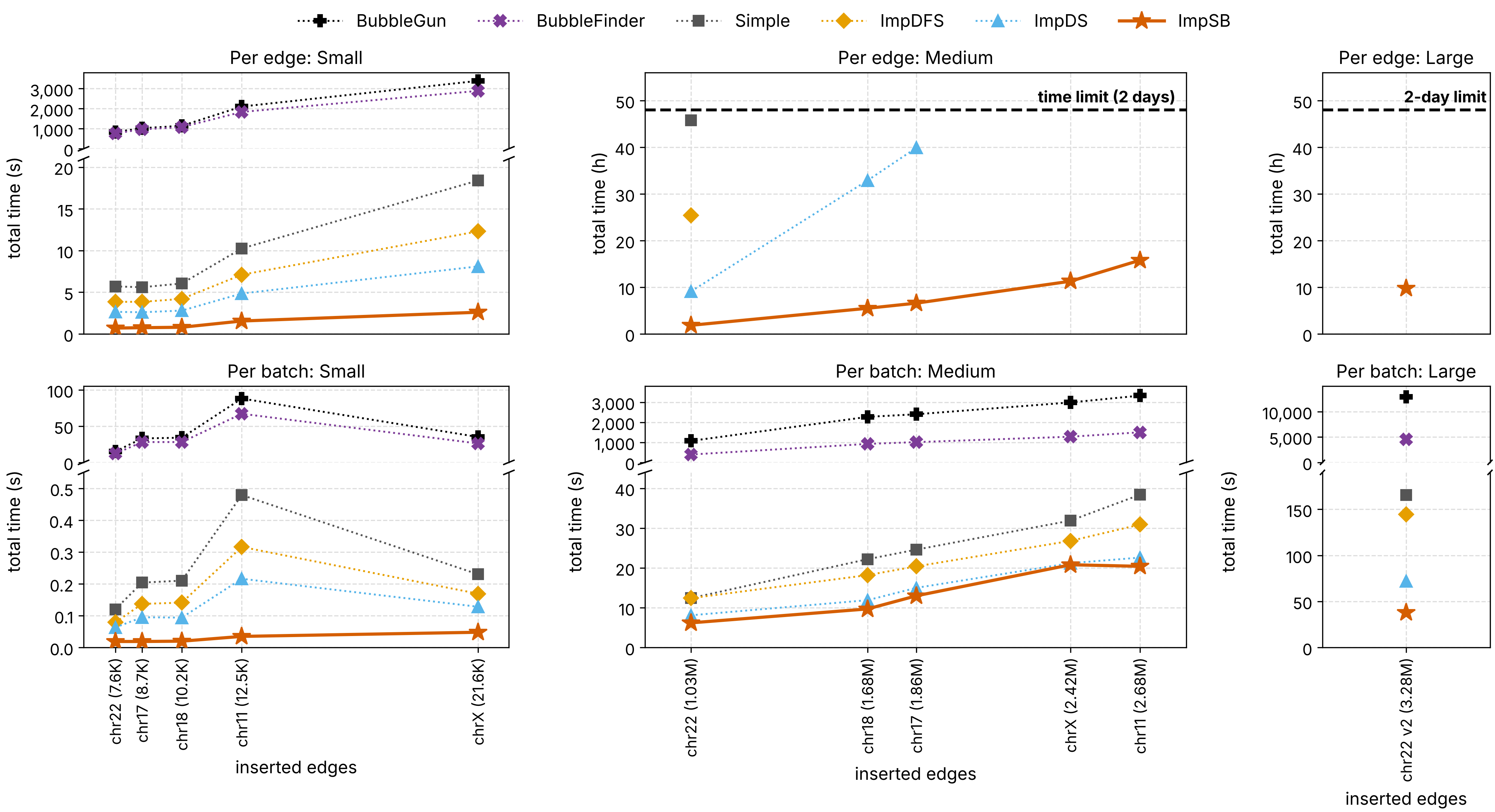}
    \caption{
    Comparison on all datasets for edge and batch updates.}
    \label{fig:Bar chat of total time2}
\end{figure}

\Cref{fig:Bar chat of total time2} compares the total time taken by the algorithms for all datasets in edge update and batch update models. 

\

\section{Conclusion}
Superbubbles are an intrinsic feature of an graphs  having practical applications in Bioinformatics. They connect with the host graph with only one entry and exit vertex and have applications ranging from error detection to representing variation among pangenomes. Dynamic graph algorithms are significant in the study of evolving pangenomes. The computation of Superbubbles in DAG requires $O(m+n)$ time, thus for $m$ edge insertions or $k$ batch insertion, trivially take $O(m^2)$ or $O(mk)$ total time. In this paper, we have designed an incremental algorithm for maintaining superbubbles in $O(mn\log \Delta)$ in DAG. We achieved this time complexity by exploiting new properties from the classical Incremental DFS algorithm and a modified BST to exploit the properties.

For the future, we have three prominent research directions. Firstly, give the VG augment function, it would be great to compare our results with VG as well. Secondly, it would be interesting to extend our results to the decremental and fully dynamic case. Finally and most significantly, given our work is limited to DAGs, the extension for  general directed and bidirected graphs would have a great impact.

\newpage
\bibliographystyle{splncs04}
\bibliography{paper}

\newpage
\appendix

\setcounter{page}{1}

\section{Static Superbubble Algorithm for Directed Acyclic Graphs}
\label{apn:staticAlgorithm}
Assume vertices are indexed by their Recursive topological order. We define $\max_o[x,y)$ for $x< y$ as the maximum index of the out neighbors of the vertices in the range $[x,y)$ (excluding $y$). Similarly, we define $\min_i(x,y]$ for $x< y$ as the minimum index of the neighbors of the vertices in the range $(x,y]$ (excluding $x$). For simplicity, we generalize the definition to $\min_i[x]$ and $\max_o[x]$ being the minimum index of an incoming neighbor of $x$ and the maximum index of an outgoing neighbor of $x$, respectively. If no in-neighbour of a vertex $x$, $\min_i(x)=-\infty$ (only for $s^*$, recall DAG has single Source $s^*$). If no out-neighbour of a vertex $x$, $\max_o(x)=\infty$ (only for $t^*$, recall DAG has single sink $t^*$). We have the following properties:

\begin{lemma} For any two vertices $s,t \in V$ we have the following:
\begin{enumerate}
    \item[(a)] If $\max_o[s,t)=t$ and  $\min_i(s,t]=s$, then $U_{st} = U^{-1}_{ts}$ and $t$ is reachable from $s$.
\label{lem:proofMatchingandReachability}
\item[(b)] If $<s,t>$ is a superbubbloid then  $\max_o[s,t)\geq t$ and $\min_i(s,t]\leq s$.
    \label{lem:proofMaxO}
\item[(c)]     If $<s,t>$ is a superbubbloid, then $\min_i(s,t]\geq s$ and $\max_o[s,t) \leq t$ .
    \label{lem:proofMinI}
\end{enumerate}
\end{lemma}
\begin{proof}
 \begin{enumerate}
     \item[(a)] 

    Since $s^*$ is the source, a path exists from $s^*$ to $s$. We find the maximum outgoing edge of $s$, i.e., $s'$ will always be less than $t$, because $\max_o[s,t)=t$, it cannot be a sink as the sink is greater than $t$. Thus, we've established a path from $s$ to $s'$, similarly, we find the maximum outgoing edge of $s'$, i.e., $s''$, again using the same argument holds ($s''$ less than $t$ because $\max_o[s,t)=t$ and it's not the sink) resulting in a path from $s$ to $ s''$. We can continue this argument until we reach $t$, making $t$ reachable from $s$.
    For any vertex $v$ inside $\tau^-1[s,t]$, we can now say there is a path from $v$ to $t$. Now let's find the minimum incoming of vertex $v$, let's say it is $v_1$, now $v_1$ has to be greater than or equal to $s$, because $\min_i(s,t]=s$ and it cannot be the $-\infty$ because it's not the source($s^*$), thus there is a path from $v_1$ to $v$. Again we'll find the minimum incoming vertex of $v_1$, let's say its $v_2$, again $v_2$ has to be greater than or equal to $s$ because $\min_i(s,t]=s$ and it cannot be the source($s^*$), thus there is a path from $v_2$ to $v$, continuing this argument we can establish a path from $s$ to $v$. $v$ turned out to be the vertex which is reachable from $s$ and $t$ is reachable from $v$, same argument can be applied to all the vertices in $\tau^-1[x,y]$, thus $U_{xy} = U^{-1}_{yx}$.

 \item[(b)]
    Since $t$ is reachable from $s$, there exists a path from $s$ to $t$ having last edge $(x,t)$ (say). In case, there is a direct edge $(s,t)$ then we assume $x=s$. $x\in \tau[s,t)$ which represents the vertices with topological order between $s$ and $t$ excluding $t$. Thus, $\max_o[s,t)\geq t$ because $x\in [s,t)$ and we have an edge $(x,t)$ as described above. Similarly, there exists a path from $s$ to $t$ having first edge $(s,y)$ (say). In case there is a direct edge $(s,t)$, then we assume $y=t$. $y \in \tau[s,t)$ representing the vertices with topological order between $s$ and $t$ excluding $t$. Thus $\min_i(s,t]\leq s$ because $y \in [s,t)$.

 \item[(c)]
    Assume $\max_o[s,t) > t$, this would mean there is a vertex $v$ such that $\tau(s) < \tau(v) < \tau(t)$ that has edge $(v,v')$ and $\tau(v') \ge \tau(v)$. Since $v$ is reachable from $s$ as $<s,t>$ is a superbubbuloid. This would make $v'$ reachable from $s$ through $v$. Now from this vertex $v'$, we cannot reach $t$, because in the topological order, edges will be on one side, edge being on other side from $v'$ will violate topological order, thus this would mean $t$ is not reachble from $v'$, which violates the matching criteria of $<s,t>$ superbubbloid, thus $\max_o[s,t) \leq t$. 
    Assume  $\min_i(s,t] < s$, this would mean there is a vertex $x$ such that $\tau(s) < \tau(x) < \tau(t)$ which is connected with a vertex $x'$ via edge $(x',x)$, and $\tau(x') < \tau(x)$. Since $t$ is reachable from $x$, it would make $t$ reachable from $x'$ via $x$, now from $s$, $x'$ cannot be reachable because it would violate the topological order, thus this would voiate the matching of $<s,t>$, therefore $\min_i(s,t]\geq s$.
     \end{enumerate}
\end{proof}

\begin{theorem}{\cite{Gartner2018}}
\label{thm:superbubbloidProof}
        The subgraph $<s,t>$ is a superbubbloid in a DAG assuming $s$ and $t$ are not source~$s^*$ and sink~$t^*$ iff $\max_o[s,t)=t$ and $\min_i(s,t]=s$.
\end{theorem}
\begin{proof}
       If $\max_o[s,t)=t$ and $\min_i(s,t]=s$, then we'll prove $<s,t>$ is a superbubbloid. We can prove this by proving the three properties. (a) \textit{Reachability:} \cref{lem:proofMatchingandReachability} (a) will prove $t$ is reachable from $s$. (b) \textit{Matching:} \cref{lem:proofMatchingandReachability} (a) will prove 
        $U_{xy} = U^{-1}_{yx}$. (c) \textit{Acyclicity:} Since the assumption is the graph $G$ is DAG, thus the subgraph $<s,t>$ will also be acyclic.
    If $<s,t>$ is superbubbloid, then we'll have to prove $\max_o[s,t)=t$ and $\min_i(s,t]=s$ is true. Let us first deal with $\max_o[s,t)=t$. If we prove $\max_o[s,t)\geq t$ and $\max_o[s,t) \leq t$, then $\max_o[s,t)=t$ will be true.
    \cref{lem:proofMaxO} (b) and \Cref{lem:proofMinI} (c) in appendix \ref{apn:staticAlgorithm} proves it, thus $\max_o[s,t)=t$. Similarly, if we prove $\min_i(s,t]\geq t$ and $\min_i(s,t] \leq t$,then $\min_i(s,t]=s$. \cref{lem:proofMaxO} (b) and \cref{lem:proofMinI} (c) in appendix \ref{apn:staticAlgorithm} proves it, thus $\min_i(s,t]=s$.
\end{proof}

\newpage

\subsection{Algorithm}

\textbf{Data Structure:} We use a stack $S$ which is going to hold the list of eligible sources of superbubble with some extra information. The data on $S$ is stored in the form of $(s_i,a_i,b_i)$ where $a_i=\min_i(s_i,x]$ and $b_i=\max_o[s_i,x)$. Here, $x$ is the last
processed $t$ if $s_i$ is the top of the stack, else $x=s_j$ where $s_j$ is the source on top of $s_i$ on the stack $S$. The minimality condition is ensured by an algorithm in a way that stack $S$ will hold only the greater nodes (in terms of topological order) than the currently processed node and the coming node's minimum incoming edges. 
\begin{algorithm}
\caption{$StaticSB(G):$ Report all superbubbles of the DAG $G$}
$\tau \gets DFS(G)$\;
$\min_i[\cdot] \gets calculateMinI()$\;
$\max_o[\cdot] \gets calculateMaxO()$\;
ComputeSB(G,$\tau$,$\max_o[\cdot]$,$\min_i[\cdot]$);
\end{algorithm}

In one scan the ComputeSB() function will calculate the superbubbles given $\tau$, $\min_i[\cdot]$ and $\max_o[\cdot]$. It will scan the vertices in the topological order and push eligible sources of superbubbles on stack with minimum incoming edge and maximum outgoing edge seen till now. Every time it scans a new vertex, it will check whether the vertex at the top of the stack makes a superbubble with current vertex by using the condition we've seen earlier that if $\max_o[s,t)=t$ and $\min_i(s,t]=s$, then it will declare them to be superbubble and remove it from the top of the stack, because that vertex will never be entry vertex of another superbubble. \\
DFS() function will take $O(m+n)$ time, and CalcualteMinI() and CalculateMaxO() will also take $O(m+n)$ time as it need to pay the degree of each vertex. The ComputeSB() function will take $O(n)$ time.

\begin{algorithm}
\caption{$ComputeSB(G,\tau,min_i[n],max_o[n]):$ Compute the superbubbles of the DAG $G$ having topological order $\tau$, and corresponding minimum incoming neighbour and maximum outgoing neighbours in $\min_i[n]$ and $\max_o[n]$ }

\For{$t$ in $1$ to $n$}{
$i = \tau(t)$ \\
\While(\tcc*[f]{remove incompatible $s$ from $S$}){$S\neq \emptyset$ \textbf{and} $S.top().s > \min_i[i]$}{
$(s_1,a_1,b_1)\gets S.pop()$\;
$S.top().a\gets\min(a_1,S.top().a)$\;
$S.top().b\gets\max(b_1,S.top().b))$\;
}
\If(\tcc*[f]{test $<s,t>$}){ $S\neq \emptyset$ \textbf{and} $S.top().b==t$ \textbf{and} $\min(S.top().a,\min_i[i])==S.top().s$}{
Add $<S.top().s,i>$ to $SB$\;

$(s_1,a_1,b_1)\gets S.pop()$\;

\If{$S\neq \emptyset$}{
$S.top().a\gets\min(a_1,S.top().a)$\;
$S.top().b\gets\max(b_1,S.top().b))$\;
}

}

$S.top().a\gets\min(\min_i[i],S.top().a)$\;
$S.push(i,\infty,\max_o[i])$\;

}
\label{algo:computeSB}
\end{algorithm}
\staticSB*

\newpage
\section{Detailed Incremental DFS in DAG}
\label{apn:incDFS}

An algorithm for maintaining a DFS forest under a sequence of edge insertion was given by  Franciosa et al~\cite{Franciosa1997}, which took $O(mn)$ total time where $n$ is the number of vertices and $m$ is the number of edges inserted~\cite{Franciosa1997}. This is better than running the static algorithm for computing the DFS forest after every edge insertion, which will take $O(m^2)$ total time with $m$ edge insertions. In addition, using memory to store the graph as an adjacency list, the algorithm takes $O(n)$ additional space. This algorithm will be the subroutine for our incremental maintenance of the superbubble algorithm. 

\begin{figure}[h]
    \centering
\includegraphics[scale=0.33]{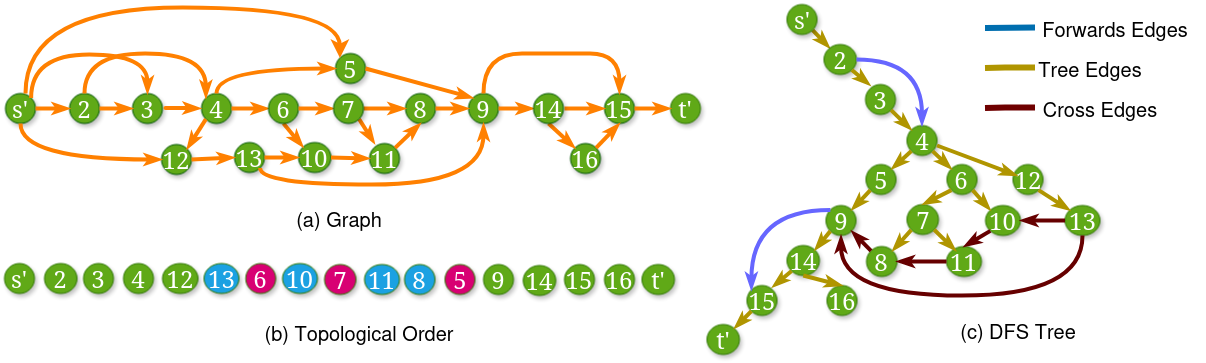}
    \caption{Graph with its DFS Tree and topological order}
    \label{fig:GraphandDFSTree}
\end{figure}

 The example of DAG, its DFS tree, and the topological order are given in \Cref{fig:GraphandDFSTree}. During the DFS Traversal, when a node is finished, i.e, it doesn't have any unvisited neighbour's or it doesn't have any children's, then assign the largest number from set ${0,....., n-1}$, where $n$ is the number of nodes in the graph, remove that element from the set and then continue, till the set is empty. Thus, every node will have a number assigned to it called inverse topological order($\tau^{-1}$), the inverse of which will give us the topological order($\tau$).

\begin{figure}[h]
    \centering
\includegraphics[scale=0.33]{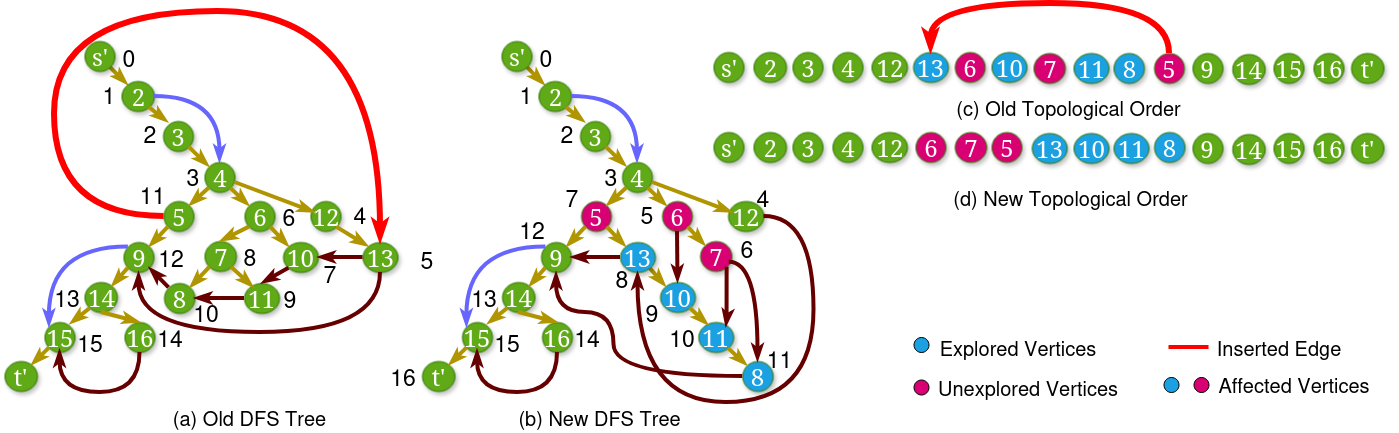}
    \caption{Incremental DFS algorithm on insertion of $(5,11)$, having affected vertices (red+blue) as $\{5,6,7,8,10,11,13\}$ among which only $\{8,10,11,13\}$ are explored (blue) and rest are unexplored.}
    \label{fig:IncrementalDFSTree2}
\end{figure}

When a new edge $(u,v)$ is inserted in the graph $G$ (see \Cref{fig:IncrementalDFSTree2}), if $\tau^{-1}(u) < \tau^{-1}(v)$, then no update is required in the DFS tree because the cross edges from right to left are allowed, and forward edges are also allowed, if $\tau(u) > \tau(v)$, then a new DFS tree need to be computed for the graph $G'=(N, M\cup (u,v))$ with a new topological order $\tau$, reverse topological order $\tau^{-1}$. It has been proved that we can just consider the following set of nodes for updating $\tau^{-1}(u)$ and $\tau$~\cite{Franciosa1997}.

$$U_G(u,v) = \{s|\tau^{-1}(u) \le \tau^{-1}(s) \le \tau^{-1}(v)\}$$

Let's call the above set of vertices as \textbf{affected vertices}. When the edge $(u,v)$ is inserted, the algorithm is going to perform partial DFS from the vertex $v$, if $\tau^{-1}(u) > \tau^{-1}(v)$. The partial DFS is going to explore all the vertices reachable from $v$. They now become reachable from $u$, their topological order and reachability will be changed, and they will be called \textbf{explored vertices}, another set of vertices for which topological order be changed but reachability remains the same; all these vertices are called \textbf{unexplored vertices}. After the partial DFS performs its job, the update procedure will update the topological order of all the affected vertices ranging from $\tau^{-1}(u)$ to $\tau^{-1}(v)$.

\incdfsThm*

\begin{observation}
During insertion of $(u,v)$ in Incremental DFS in DAG, the explored vertices have the following properties
\begin{enumerate}
    \item[(a)] The updated DFS tree has all the explored vertices in a child subtree of $u$ with the root $v$, with the remaining vertices unchanged.
    \item[(b)] A vertex is explored during the partial DFS if and only if it becomes reachable from a new vertex.
\end{enumerate}
\end{observation}
\begin{proof}
    \begin{enumerate}
    \item[(a)] Directly follows from the partial DFS traversal~\cite{Franciosa1997}.
    \item[(b)] Assume that a vertex $w$ where $\tau{-1}(u) < \tau{-1}(w) < \tau{-1}(v)$ is explored during partial DFS. The partial DFS would have started from vertex $v$. $v$ has changed its reachability and $w$ could only be explored if it is reachable from $v$, now that $w$ is reachable from $v$ and due to the insertion of edge $(u,v)$, it is reachable from $u$ as well, thus it also has to change its reachability to maintain a valid DFS tree and topological order, thus $w$ has changed its reachability. Now, assume a vertex $x$ has changed its reachability during insertion of an edge $(u,v)$. This means that $x$ became reachable from vertex $u$ through $v$, otherwise it would have already been reachable from $u$, partial DFS will start from vertex $v$, and since $x$ turned out to be reachable from $v$, it will also be explored. 

    \label{observation:dfsTree}
    \end{enumerate}
\end{proof}

\reachArg*
\begin{proof}
 Since a vertex is explored when it changes its reachability, throughout the algorithm, the vertex can change its reachability $n$ times because there are $n$ vertices in the graph, thus, a vertex is explored $O(n)$ times through the algorithm.
\end{proof}
\explorednonexplored*
\begin{proof}
    \begin{enumerate}
    \item[(a)] Since the unexplored vertices have not changed their reachability, their position in the DFS tree by definition will not be affected, which would result in the same relative topological order.  
    \item[(b)] Among all the affected vertices due to the insertion of an edge $(u,v)$, the explored vertices will change their reachability and will become child tree of the vertex $u$~\cref{observation:dfsTree}, rest of the vertices will stay at their position. Thus, the topological order of all the explored vertices will be greater than the vertex $u$; the topological order of the vertex $u$ was greater and will remain greater than the unexplored vertices because it comes before them in the DFS tree. Thus the topological order of explored vertices will be the largest among all the affected vertices.
    
\end{enumerate}
\end{proof}

\newpage

\section{Detailed description of  Modified BST}
\label{apn:ds}
For every node in graph $G$, we maintain a single balanced binary search tree (BST), denoted as $T$.  Each node in $T$ corresponds directly to a node in the graph $G$, but the keys in $T$ are the original node labels of $G$, not their positions in the recursive topological order, denoted as $\tau$. However, each node in $T$ maintains a reference to $\tau$, enabling $T$ to indirectly respect the recursive topological order of $G$ during Operations. Despite using labels as keys, the BST’s inorder traversal implicitly follows $\tau$ by dynamically comparing the nodes’ stored $\tau$ values.

The Structure of $T$ is maintained such that inorder of the tree respects the $\tau$. This design technique ensures that all operations in $T$ such as insertion, deletion, minimum, maximum can leverage topological order indirectly. When any operation is carried out on $T$, it uses the key (i.e., graph node label) to access the corresponding node in $G$, which then provides access to $\tau$. As a result, operations can use $\tau$ to maintain balanced binary search tree properties, even though $\tau$ is not explicitly the sorting key.

When a new edge $(u,v)$ is added to $G$. Some vertices in the graph are affected while others are not~\cite{Franciosa1997}. The affected vertices can be further categorized into explored and unexplored vertices. The recursive topological order of non-affected vertices will not be changed upon insertion of an edge~\cite {Franciosa1997}, thus nodes in the tree that correspond to non-affected vertices of $G$ do not need to be modified in any way, preserving computational efficiency.

For unexplored vertices, there relative recursive topological order remains unchanged during the insertion of an edge~(\Cref{lem:exploredNonexplored}). Since $T$ is keyed on node labels, and not on $\tau$, these nodes also maintain their correct order in $T$. Therefore, no need to reinsert or rebalance these nodes in $T$, which avoids unnecessary overhead.

However, explored vertices are impacted by changed in $\tau$. To account for their $\tau$, we must delete these nodes from $T$ and reinsert them for the new $\tau$. This process ensures $T$ remains consistent with the updated structure of $G$. Since $T$ has access to updated $\tau$, the reinsertion process will correctly maintain the ordering properties of $T$.

From an algorithmic complexity perspective, both deletion and insertion operations in a balanced binary search tree take $O(\log \Delta)$ time. Hence, updating the structure of $T$ due to changes in $\tau$ for explored vertices also adheres to this time bound. As a result, the approach maintains efficiency in dynamic settings, enabling fast calculation of $\min_i[.]$ and $\max_o[.]$, which are obtained by computing the minimum and maximum elements in $T$, again in $O(\log \Delta)$ time.

The idea is illustrated in \cref{fig:BinarySearchTree}.
\begin{figure}
    \centering
\includegraphics[scale=0.38]{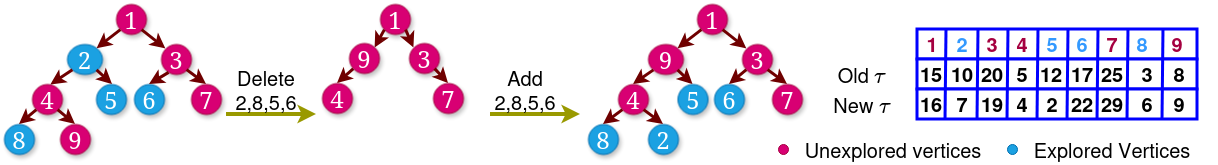}
    \caption{BinarySearchTree}
    \label{fig:BST}
\end{figure}    

\newpage

\section{Detailed Incremental Superbubble Algorithm}
\label{apn:algo}


\subsection{Data structures} The algorithm maintains the following data structures:
\begin{itemize}
    \item $\min_i[v]:$ The incoming neighbour having minimum topological order
    for each $v\in V$
    \item $\max_o[v]:$ The outgoing neighbour having minimum topological order
    for each $v\in V$
    \item $in_\tau[v]:$ A modified BST $in_\tau[v]$ having incoming neighbours for each $v\in V$. 
    
\end{itemize}

\subsection{Algorithm}
The algorithm for incremental superbubbles uses two primary subroutines: Preprocess$(G)$ and Insert$(u, v)$.

\begin{algorithm}
\caption{$IncrementalSuperbubble(G):$ 
Maintain a list of all superbubbles of the DAG $G(V,E)$ under the insertion of edges.}
\label{algo:incrementalAlgorithm2}
\begin{multicols}{2}

\textbf{Preprocess$(G)$:}\\
$\tau \gets
DFS(G)$\;
Initialize $\min_i[\cdot], \max_o[\cdot]$ using $\tau$\;
\lForAll{$(u,v) \in E$}{
        $in_\tau[v].add(u)$
    }
\BlankLine
\BlankLine
\BlankLine
\textbf{Insert$(u,v)$:}\\
$\min_i[v]=\min\{\min_i[v],\tau(u)\}$\;
$\max_o[u]=\max\{\max_o[u],\tau(v)\}$\;
$in_\tau[v].add(u)$\;
\BlankLine
\BlankLine
$\{\cal E,\tau'\}\gets $IncrementalDFS$(u,v)$\;

\columnbreak
\ForAll{$x\in \cal E$}{   
   \lForAll{edges $(x,y)\in E$}{
       $in_\tau[y]$.delete$(x)$
   }
}
Update $\tau$ using $\tau'$\;

\ForAll{$x\in \cal E$}{   
   \ForAll{edges $(x,y)\in E$}{
       $in_\tau[y]$.add$(x)$\;
       $\min_i[y]\gets$ Minimum in $in_\tau[y]$\;
   }
   
   \ForAll{edges $(y,x)\in E$}{
       $\max_o[y]\gets \max\{\max_o[y],\tau(x)$\}\;
   }
}
   ComputeSB(G,$\tau$,$\max_o[\cdot]$,$\min_i[\cdot]$);
   \end{multicols}
\end{algorithm}

The Preprocess$(G)$ subroutine computes the recursive topological order ($\tau$), the arrays $\min_i[\cdot]$ and $\max_o[\cdot]$, as well as the modified balanced binary search trees $in_\tau[\cdot]$ for every vertex. The recursive topological order $\tau$ is calculated using the DFS$(G)$ function. The arrays $\min_i[\cdot]$ and $\max_o[\cdot]$ are computed by traversing all edges incident on every node to determine the minimum and maximum incoming/outgoing neighbours according to the current $\tau$. Similarly, the modified balanced binary search trees $in_\tau[\cdot]$ are updated by visiting each edge incident on every vertex.

The Insert$(u, v)$ routine firstly updates $\min_i[v]$, $\max_o[u]$ and $in_\tau[v]$. Then it invokes the IncrementalDFS$(u, v)$ subroutine and manages the update of \textit{explored} vertices in the trees, followed by the corresponding updates to $\min_i[\cdot]$ and $\max_o[\cdot]$. The IncrementalDFS$(u, v)$ function returns two outputs: the set of explored vertices $\mathcal{E}$, and the updates in recursive topological order $\tau'$. 

For each explored vertex $x \in \mathcal{E}$ and each edge $(x,y)\in E$, we invoke delete$(x)$ to remove it from the appropriate binary search tree $in_{\tau}[y]$ using the old topological order, and later add$(y)$ to reinsert it using the new topological order after it is updated. Since the BST $in_\tau[y]$ has access to the old $\tau$, it does not violate the inorder requirements of BST while performing the deletion. Therefore, when we reinsert a vertex like $x$, it is automatically positioned based on the updated $\tau$ using $\tau'$ returned by IncrementalDFS$(u, v)$. We also update the corresponding $\min_i[y]$ while updating $in_\tau[y]$ if required. To update $\max_o[y]$ it is sufficient to simply check all explored vertices $x$ where $(y,x)\in E$. 

These operations are applied only to explored vertices, as their relative topological order changes and must be corrected in $in_\tau[\cdot]$. In contrast, for unexplored vertices, although their actual topological values may change, their relative order with respect to each other remains unchanged. Hence, their contributions to $\min_i[\cdot]$ and $\max_o[\cdot]$ remain valid, and no updates are required in the binary search trees for those vertices.

\newpage
\subsection{Analysis}
We shall now analyze the preprocessing and update time of \Cref{algo:incrementalAlgorithm2}.
The preprocessing procedure clearly performs a DFS traversal and computes $\min_i[\cdot]$ and $\max_o[\cdot]$, which processes each edge $O(1)$ times, requiring overall $O(m+n)$ time. For computing $in_\tau[\cdot]$ we use BST operation for each edge requring total $O(m\log \Delta)$ time. During an update, the incremental DFS algorithm requires $O(mn)$ total time~\cite{Franciosa1997}, which creates updates in the topological order $\tau'$. The process of updating $\min_i[\cdot]$ and $\max_o[\cdot]$ requires to visit each neighbour $x$ of an explored vertex $y$, as well as performing updates to binary search trees $in_\tau[x]$ in $O(\log \Delta)$ time. Recall that each vertex is explored $O(n)$ times during the algorithm (\Cref{obs:reachArg}), hence visiting its neighbors $O(n)$ times throughout the algorithm. Thus, each neighbor of the explored vertex requires $O(\log \Delta)$ for updating $in_\tau[x]$ $O(n)$ times throughout the algorithm, resulting in total $\sum_{v\in V} deg(v) \times O(n\log \Delta)= O(mn\log \Delta)$ time. 

\incSB*

\begin{remark}
The $O(mn\log \Delta)$ incremental algorithm is much better than running a static algorithm after every edge update in $O(m^2)$ time. Moreover, since the current state-of-the-art algorithms for maintaining the Recursive topological order itself require $O(mn)$ time, improving the incremental superbubble will require improving the Recursive Topological order.
\end{remark}

\subsection{Correctness}
The incremental superbubble algorithm's correctness follows from three components:

\begin{enumerate}
    \item \textbf{Incremental Topological Order:} 
    The correctness of the recursive topological order $\tau$ under edge insertions follows directly from Franciosa et al.~\cite{Franciosa1997}. Their incremental DFS algorithm preserves the DFS tree invariants, which in turn guarantees a valid topological order for directed acyclic graphs (DAGs).
    
    \item \textbf{Superbubble Subroutine:} 
    The \textsc{computeSuperbubble} subroutine's correctness is established by Gartner et al.~\cite{Gartner2018}. Given valid $\min_i[\cdot]$ and $\max_o[\cdot]$ values, their algorithm provably identifies all superbubbles in linear time for DAGs.
    
    \item \textbf{Maintenance of $\min_i[\cdot]$ and $\max_o[\cdot]$:} The correct values are maintaied through:

    \begin{enumerate}
        \item \textbf{Non-affected vertices:} Preserve their original $\tau$-order by~\cite{Franciosa1997}
        \item \textbf{Unexplored vertices:} Maintain relative order via~\cref{lem:exploredNonexplored} (a).
        \item \textbf{Explored vertices:} We need to describe it for both $\min_i[\cdot]$ and $\max_o[\cdot]$ individually.
        \begin{enumerate}
            \item \textit{Deletion and reinsertion preserves BST properties for $\min_i[\cdot]$.}
                  
            Together, these guarantee valid $\min_i[\cdot]$ and $\max_o[\cdot]$ values after updates.\\
Insertion of the edge $(u,v)$ inside the graph will result in explored vertices and unexplored vertices. Unexplored vertices will result in the same relative topological order \Cref{lem:relativeTO}. Thus, those vertices in the $in_\tau[\cdot]$ will be in their correct order, and no change is required. The relation of unexplored vertices and non-affected vertices in $in_\tau[\cdot]$ will remain the same. The vertices that are explored will be first deleted and then added, they will attain their correct position in the $in_\tau[\cdot]$ because the unexplored vertices in $in_\tau[\cdot]$ are already in the correct order and addition and deletion of the explored vertex having access to new $\tau$ will result in the correct ordering of $in_\tau[\cdot]$.
\item \textit{Evaluating updated values topological order of explored vertices preserves $\max_o[\cdot]$.}\\
For the in-neighbours $y$ of $x$, if the $\max_o[y]$ was not in the affected vertices, it does not change. If $\max_o[y]$ was in the affected vertices, but $y$ had not explored out-neighbour, it does not change. Otherwise,  $\max_o[y]$ is updated to one of the explored vertices, which are evaluated.
 \end{enumerate}
\end{enumerate}
   \end{enumerate}

\newpage

\section{Incremental DFS with Batch Updates}
\label{apn:incDFSB}
We now describe the modified incremental DFS algorithm for DAGs~\cite{Franciosa1997}, which allows faster insertion for batch updates. Let $U$ be a batch of edges added to the graph $G$. Note that $U$ can potentially contain newly added vertices, however for sake of simplicity we assume no new vertex is added. The case will be dealt with separately. Let the DFS tree that is maintained for the graph under updates be $T$. Recall that $\tau$ represents the recursive topological order (reverse post order traversal of $T$) which is also maintained using $T$. Here $\tau(u)=i$ and $\tau^{-1}(i)=u$ represents that topological order of vertex $u$ is $i$.

The incremental DFS for batch updates can be trivially maintained by performing the original incremental DFS subroutine individually for each inserted edge. Though the total running time remains $O(mn)$, the individual update time for each edge is $O(m)$, resulting in batch update time of $O(m|U|)$. However, the batch update time can be trivially $O(m)$ by recomputing from scratch. Similarly, if the number of batches is $k$, the total update time for this trivial recomputation is $O(mk)$, which is better if $k=o(n)$. We thus extend the classical incremental DFS algorithm for DAGs to handle batch edge updates requiring $O(\min\{mn,mk\})$ total time with worst case update time of $O(m)$.

\begin{algorithm}
\caption{$IncrementalDFS(G):$ Maintain the DFS tree of the DAG $G$ under insertion of edges occurring in batches}
\label{algo:incDFSBatch}
\begin{multicols}{2}
\textbf{Preprocess$(G)$:}\\
$(T,\tau) \gets
DFS(G)$\;
\For{$i\in [1,n]$}{
$update[i]\gets \emptyset$\;
$visited[i]\gets 1$\;
$marked[i]\gets 0$\;
$InTopOrder[i] \gets0$\;
$shift[i] \gets 0$\;}
\BlankLine
\textbf{IncrementalDFS}$(u,v)$:
\BlankLine
\If{$marked[v]==0 \space \&\& \space \tau[v] < \tau[U] $} {
$marked[v] \gets1$\;
$visited[v] \gets 1$\;
\ForAll{edges $(v,w)\in E$}{
    IncrementalDFS$(v,w)$\;
   }
   $localshift\gets localshift + 1$\;
   $globalshift \gets globalshift + 1$
   $InTopOrder[v] \gets globalshift$\;
   $updated[\tau[v]]\gets \emptyset$\;
}
\BlankLine
\textbf{Update$(u,v)$:}\\
\BlankLine
$shift = 0$\;
\For{$i \in [u,v]$}{
$index \gets \tau^{-1}[u]$\;
\uIf{$marked[index] == 1$}{
$\tau[index] \gets MaxTop - InTopOrder[index] + 1$\;
}
\Else {
\uIf{$shift[index] != 0$}{
$shift = shift + shift[index]$\; 
$\tau[index]\gets MaxTop - shift$\;
$shift \gets shift + 1$\;
}
\Else{
$\tau[index]\gets MaxTop - shift$\;
$shift\gets shift + 1$\;
}

}
}

\columnbreak
\textbf{Insert$(U)$:}\\

$\tau_{max}\gets 0$\;
$\tau_{min} \gets \infty$;\\
\For{$(u,v)\in U$}{
Add $(u,v)$ to $E$ and $update[\tau(u)]$\;

\lIf{$\tau_{max}<\tau(u)$}{
$\tau_{max}\gets \tau(u)$
}
\lIf{$\tau_{min}>\tau(v)$}{
$\tau_{min}\gets \tau(v)$
}
}
$MaxTop \gets \tau_{max}$;\\
$MinTop \gets \tau_{min}$;\\
\lFor{$i\in [1,\tau_{max}]$}{
$visited[\tau^{-1}(i)]\gets 0$
}

\While{$\tau_{max}>0$}{
\If{$visited[\tau^{-1}(\tau_{max})]=1$}{
$\tau_{max} \gets \tau_{max} - 1$\;
\textbf{continue}\;
}
    $visited[\tau^{-1}(\tau_{max})]\gets 1$\;
    \If{$updated[\tau_{max} == \phi]$}{
    $globalshift \gets globalshift + 1$
    }
    \While{$update[\tau_{max}]\neq \emptyset$}{
    $(u,v)\gets$ Remove first edge from $update[\tau_{max}]$\;
    $U \gets u$\;
    IncrementalDFS($u$,$v$)\;
    $shift[u] \gets localshift$\;
    $localshift \gets 0$\;
    $globalshift \gets globalshift +1$\;
    }
    $\tau_{max}\gets \tau_{max}-1$\;
    
}
$Update(MaxTop, MinTop)$\;

\end{multicols}
\end{algorithm}

\newpage

\noindent
\textbf{Data structures.}
We maintain the list of edges from each vertex according to its topological order as:

$update[i]:\{(u,v)\in U, u=\tau^{-1}(i)\}$

We store in $\tau_{max}$ the maximum topological order from which a potential edge insertion remains to be processed within the batch update. We use $T,\tau$ and the $visited[\cdot]$ array similar to classical incremental DFS.

\noindent
\textbf{Algorithm.}
At its core, the algorithm essentially orders the edges of a batch to be processed in such a way that the same vertex is not \textit{explored} multiple times while processing the entire batch. In particular, we process it in decreasing topological order of the source vertices. 
Since it is also the increasing post order in $T$ of the source vertices, any future edge processing does not affect the vertices having a lower post order in $T$. Moreover, any edge to such a vertex with a lower post order in $T$ is a valid cross edge of the DFS tree. This is ensured by marking only the vertices with lower topological order (hence higher post order) as \textit{unvisited}, which shall hence be explored. These explored vertices are henceforth moved as a subtree of the original source vertex, which will not be affected by the future edge insertions in the batch.
As we move to processing edges with lower topological order, the current vertices are marked as visited so that they are not explored. After processing all the edges in $U$, we update the topological order as the reverse post order traversal of $T$.
The correctness of the algorithm follows from the description above.

\begin{remark}
    The topological order of only the vertices having $\tau$ within  $[\min_{(u,v)\in U}{\tau(u)},\max_{(u,v)\in U}{\tau(v)}]$ needs to be updated. This can be updated efficiently similar to \cite{Franciosa1997}, by storing the corresponding change in $\tau$ for each vertex when it is processed. 
\end{remark}

\begin{remark}
    In case the newly inserted edges are also incident on new vertices, we assume they are allotted indices after the current $n$ and simply use dynamic arrays for storing $visited[\cdot]$ and $update[\cdot]$ for the updated $n$. Additionally, since we assume the DAG is connected, such vertices will have incoming edges from some existing vertex $v$ (or another connected new vertex) and hence can easily be processed while processing $v$. Note that in this case $\tau$ will be updated for vertices having $\tau$ in $[\min_{(u,v)\in U}{\tau(u)},n]$ to add new vertices.
\end{remark}

\noindent
\textbf{Analysis.} The preprocessing simply computes $T$ and $\tau$ in $O(m+n)$ time, and initializes the data structures. For processing a batch of edges $U$, the corresponding $update[\cdot]$ list and $\tau_{max}$ are computed in $O(|U|)$ time, and $visited[\cdot]$ array is updated in $O(n)$ time. The while loop now requires $O(n+|U|)$ time to process all $update[\cdot]$ lists, where each vertex $v$ is \textit{explored} exactly once in $O(deg(v))$ time, and then marked visited which requires $O(m)$ time. Finally, $\tau$ can be updated in $O(n)$ time. Thus, the update time is bounded by $O(m+n+|U|)=O(m+n)$. For total update time, the analysis of the classical incremental DFS algorithm is applicable as each vertex explored in an update, is reachable by a new vertex which happens $O(n)$ times for a vertex in the incremental setting, requiring $\sum_{v\in V}deg(v)\times O(n)=O(mn)$ total time. Thus, we get the following theorem:


\begin{theorem}[Batch Incremental DFS]
    Given a DAG $G(V,E)$ having $n$ vertices and $m$ edges inserted in $k$ batches, its DFS and recursive topological order cna be maintained after $O(m+n)$ preprocessing in $O(m+n)$ worst-case update time and $O(\min\{mn,mk\})$ total update time.
\end{theorem}

\newpage
\section{Superbubble heuristic}
The core idea of our heuristic is as follows: On insertion of an edge $(u,v)$ the recomputation is restricted to its closest enclosing superbubble $<s,t>$. We have further simplifications for the different cases of edge insertions on possibly new vertices. We use the following additional data structure and notations.

\subsubsection*{Superbubble Tree $T$:}
The hierarchical representation of nested superbubbles forms of a tree,  where a superbubble $<s,t>$'s parent is the smallest superbubble $<s',t'>$  having $<s,t>$ as its internal vertices or $\tau(s')< \tau(s)< \tau(t)< \tau(t')$. This is ensured because two superbubbles can only have common vertices if one is nested in the other. The superbubble formed by the unique source and sink $<s^*,t^*>$ (see \Cref{sec:prelims}) forms the enclosing superbubble for the whole graph, and hence the root of $T$. 
We also define the smallest enclosing superbubble of a vertex $u$ (or edge $(u,v)$) as the lowest superbubble $<s,t>$ in $T$, such that $\tau(s)\leq \tau (u)\leq \tau(t)$ (or $\tau(s)\leq \tau (u)<\tau(v) \leq \tau(t)$). Note that any other superbubble $<s',t
>$ satisfying the above inequality must have $\tau(s')<\tau(s)<\tau(t)<\tau(t')$, making $<s,t>$ the smallest enclosing superbubble.

\begin{lemma}
Given a graph and its superbubble tree $T$, the insertion of an edge $(u,v)$ having the smallest enclosing superbubble of $u$, $v$ and $(u,v)$ being $<s_u,t_u>,<s_v,t_v>$ and $< s,t>$ respectively, we have the following:
\label{lem:propIns}
\begin{enumerate}
    \item Only the superbubbles along the path $<s_u,t_u>$ to $<s,t>$ and $<s_v,t_v>$ to $<s,t>$ in $T$ are affected (destroyed).
    \label{lem:died}
    \label{lem:survive}
    \item Every newly created superbubble $<s',t'>$ contains both $u$ and $v$, and is a child of $<s,t>$ in $T$.
\label{lem:containment}
 \label{lem:locality}
    \item 
    If $u$, $v$ or both are newly inserted vertices, $<u,v>$ is the only superbubble created (if any).
    \label{lem:newVertices}

\end{enumerate}
\end{lemma}

\begin{proof}
    \begin{enumerate}
        \item 
    Superbubbles on $<s_u,t_u>$ and $<s_v,t_v>$  will have an edge $(u,v)$ bypassing their exit and entry vertices, which will violate the matching property, so they are no longer superbubbles. Superbubbles not along the path from $<s_u,t_u>$ to $<s,t>$  or $<s_v,t_v>$ to $s,t>$ survive because neither $\{u,v\}$ is their internal vertices, nor can $u$ be an entrance and $v$ an exit. So none of the properties of these superbubbles are being violated, hence are not affected. 

\item Let $N=<s',t'>$ be the new superbubble created with vertex set $U$. Suppose $N$ does not contain $(u,v)$; thus, by definition, neither $u$ is an interior nor an entrance, and neither $v$ is an interior nor an exit vertex of $N$. We show $N$ was already a superbubble before the insertion. The forward search from $s'$ to $t'$ in $N$ can use the new edge $(u,v)$ only after reaching some $u\neq t$, which would make $u$ an interior or entrance vertex, but that would violate the assumption that $(u,v)$ is not contained in $<s,t>$. Similarly, a backward search from $t'$ can use $(u,v)$ only after reaching some $v \neq s$, which would make $v$ an interior or exit vertex; again, it violates the assumption. It means that $U$ for $N$ before and after the insertion is the same; thus $N$ was already a superbubboid before the insertion. Now, let's say there was $t'' \in U$ before the insertion such that $<s,t'>$ was a superbubbloid. This $<s,t''>$ will be a superbubbloid after the insertion because its vertex set is the subset of $U$; thus, it will not contain $(u,v)$. But $<s,t''>$ being a superbubbloid after the insertion will result in $<s',t'>$ not being minimal, which would be a contradiction; thus, $<s,t''>$ was not a superbubbloid before the insertion, which means $<s',t'>$ was a superbubble before the insertion, which would contradict $<s',t'>$ is a new superbubble; thus, $(u,v)$ is contained in $N$.
    
    After insertion of $(u,v)$,if $u$ was sink or $v$ was source, then $<s,t>$ is the artificial superbubble, which is the whole graph, so by definition any newly created superbubble lie inside $<s,t>$. Since $(u,v)$ is contained in $<s',t'>$ and $<s,t>$ so either $<s,t>$ is nested in $<s',t'>$ or $<s',t'>$ is nested in $<s,t>$. Since $<s',t>'$ is new and $<s,t>$ is old, and new superbubbles can only be created inside $<s,t>$, which means $s'$ and $t'$ will be interior vertices of $<s,t>$, resulting in $<s',t'>$ being nested in $<s,t>$.

\item     If $u's$ only child is $v$ and $v'$ only child is $u$, then $<u,v>$ is trivial superbubble by definition. If $u$ is new, this means $u$ doesn't have a real parent, and its only child is $v$. A new superbubble must contain $(u,v)$ (\Cref{lem:containment}) in this case $u$ can be only the entrance of the new superbubble. If $v$ doesn't have a parent other than $u$, then $<u,v>$ will be a trivial superbubble. Any longer superbubble will have $(u,v)$ contained in it, thus won't be minimal. If $v$ does have parents other than $u$, then $u$ must also reach them as well, but the only way forward for $u$ is $v$. Thus no new Superbubble other than $<u,v>$. If $v$ is new, meaning its only real parent is $u$ and it has no children. A new superbubble must contain $(u,v)$ (\Cref{lem:containment}), which means $v$ can be the only exit vertex. If $u$ doesn't have a child other than $v$, then $<u,v>$ will be a trivial superbubble. Any longer superbubble will contain $<u,v>$, thus will not be minimal. If $u$ had other children, then they must reach $v$ as well, but $v$ is new and has only $u$ as a parent, thus no new superbubble other than $<u,v>$.

    \end{enumerate}
\end{proof}

\newpage

As a result we have the following property exploited by the superbubble heuristic:

\begin{lemma}
\label{lem:rescanEblock}
    On insertion of an edge $(u,v)$, it is sufficient to compute superbubbles on the graph induced by $<s,t>$, the smallest enclosing superbubble of $(u,v)$ in $T$.
\end{lemma}

\begin{proof}
    Let's say $<a,b>$ will be a superbubbloid in $<s,t>$, if forward search from $a$ and backward search from $b$ yields the same set. The only edges $G$ has beyond $E's$ own are edges leaving $t$ and edges entering $s$. So the search for $<a,b>$ in $G$ might give a different result only if they reach $s$ and $t$. Suppose forward search from $a$ reaches $t$ with $b \neq t$; then $t$ would have to reach $b$, creating a cycle, so that pair fails in both graphs. Similarly, if backward search from $b$ reaches $s$, it also creates a cycle, and that pair fails in both graphs; thus, superbubbles in the graph induced by $<s,t>$ and search for superbubbles in graph induced by $<s,t>$ in $G$ are the same.
\end{proof}

\begin{figure}
    \centering
\includegraphics[scale=0.38]{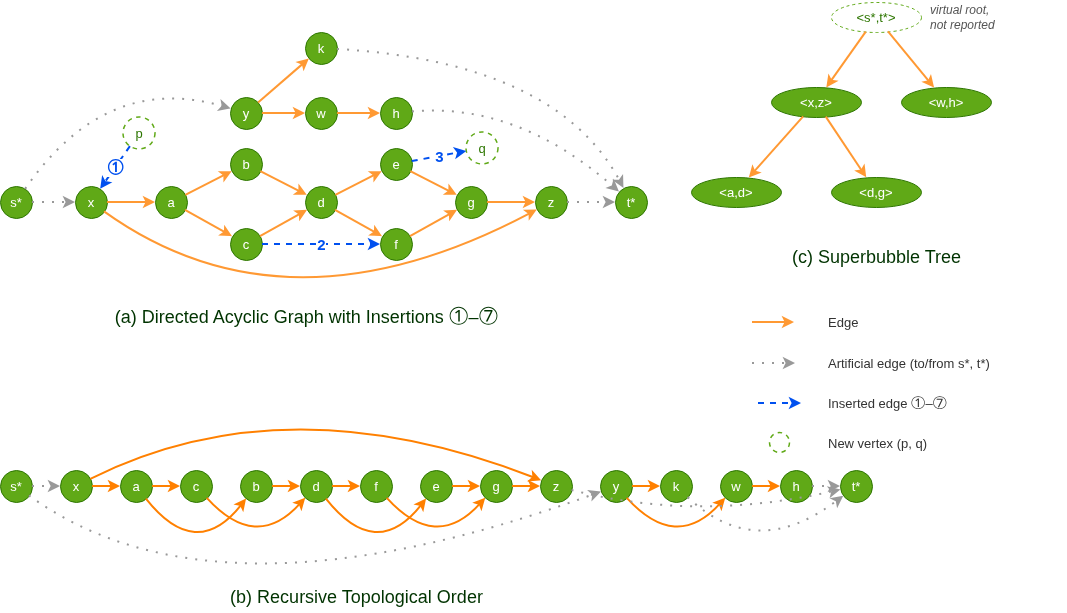}
    \caption{Superbubble changes with edge insertion}
    \label{fig:superbubbleheuristic}
\end{figure}

\Cref{fig:superbubbleheuristic} shows a graph with its superbubble tree and recursive topological order. Insertion $1$ and $3$ are insertions containing new vertices, thus creating trivial superbubbles $<p,x>$ and $<e,q>$. Insertion $2$ is the forwards insertion with closest enclosing superbubble $<x,z>$ destroying superbubbles $<a,d>$ and $<d,g>$ and creating a new superbubble $<a,g>$

\newpage
\section{Graph Construction and Datasets}
\label{apn:Datasets}
\subsection{Overview}
We use three groups of datasets of increasing size (Table~\ref{tab:datasets}), each with a different role.
\begin{itemize}
  \item \textbf{Small graphs} (16--23k vertices, $>100$ haplotypes) are small enough for every algorithm and both external tools to finish in every setting, including recomputation after each of the $\approx$20--30k edge insertions. They give a complete step-by-step comparison of all variants, which we used to find the bottleneck of each variant and guide the design.
  \item \textbf{Medium graphs} are the same five chromosomes from the published HPRC release~1 graph (1.3--3.5M vertices, 89 haplotypes). They test whether the algorithms scale to real chromosome-scale pangenomes.
  \item \textbf{Large graph} is chr22 of HPRC release~2 (3.1M vertices, 463 haplotypes), the largest public human pangenome. It tests the algorithms at the scale of current releases.
\end{itemize}
The two HPRC graphs are the community's reference pangenomes and are used as published. The small graphs are built by our own pipeline, which makes sure they are DAGs. All other graphs are converted to DAGs by the method described in \Cref{sec:method}.

\subsection{Small graphs}
\paragraph{Assemblies.} We downloaded the haplotype-resolved assemblies of the HPRC release2 2025 from the HPRC assembly hub (UCSC Genome Browser), with the corresponding NCBI records, as FASTA files. Each assembly is one haplotype of one individual and contains all chromosomes. We validated each file, normalized the headers to \texttt{sample\#haplotype\#chromosome}, and extracted chromosomes 11, 17, 18, 22 and X into one FASTA per haplotype and chromosome. A haplotype is included for a chromosome only if [selection rule, e.g.\ the chromosome is assembled as a single sequence / passes the size filter], this is why the number of haplotypes differs between chromosomes. Haplotypes are processed in a fixed, deterministic order.

\paragraph{Construction.} For each chromosome, we build a reference-anchored graph with minigraph~\cite{li2020design} [0.21-r606, --inv=no], starting from T2T-CHM13 reference, and adding the haplotypes in this order; minigraph adds structural variation of at least [50]\,bp as new vertices and edges. We then align each haplotype back to the graph with minichain~\cite{haplotypeaware} [cite, version], which records a path (walk) per haplotype; the walks give each haplotype's batch of edges. The resulting GFA is converted to a DAG (Appendix~\ref{sec:method}) and to a numeric edge list, the common input of all algorithms.

\subsection{Medium and Large graphs: HPRC Minigraph-Cactus graphs}
We downloaded the GRCh38-based Minigraph-Cactus graphs of HPRC release~1~\cite{liao2023draft} and release~2~\cite{lucas2026hprc2} and extracted the chromosome components (chr11, chr17, chr18, chr22 and chrX for release~1; chr22 for release~2). Each graph contains the GRCh38 walk and one or more walks per haplotype; a haplotype whose chromosome is split into several contigs has several walks, which we merge into one batch in walk order. The reference walk forms the base graph, and each haplotype adds its new vertices and edges as one batch. Unlike the small graphs, these graphs also contain small variants (SNPs and short indels), which is why they are about $100\times$ larger for the same chromosome.

\subsection{DAG Conversion}\label{sec:method}
\paragraph{\textbf{Small Graphs:}}  The minichain graph is converted into the input of our algorithms in [four] steps. 

(1)~\emph{Orientation:} every vertex is given one orientation with the rule that forward stays forward and backwards becomes a copy, thus every link and walk is rewritten, so that each link becomes a directed edge, links that cannot be oriented consistently (inversions) are removed. (2)~\emph{DAG check:} we verify by topological sorting that the directed graph is acyclic; graphs that fail the test are rejected. (3)~\emph{Haplotype order:} each haplotype walk is reduced to the edges it adds that are not yet in the graph, and the haplotypes are sorted in a fixed order, the reference first; this defines the sequence of batches. (4)~\emph{Edge list:} vertices are renumbered $0,\dots,n-1$ and the graph is written as a numeric edge list, one batch per haplotype, which is the common input of all algorithms and tools.

\paragraph{\textbf{Medium and Large Graphs:}} We sourced these graphs from Minigraph-cactus Graphs. The HPRC graphs are bidirected and contain cycles, so we convert each of them into a DAG in one pass over its GFA file. Each haplotype walk is first oriented to agree with the reference, by reversing walks that traverse most of their reference vertices against GRCh38. Every vertex is then given a single orientation: the reference strand for reference vertices, and the majority orientation of the haplotype walks for all others. With these orientations, each link becomes a directed edge, except links that join opposite strands (inversions) and self-loops, which are removed. The remaining cycles are broken by a DFS from the first reference vertex that visits neighbours in order of their reference coordinate and removes every back edge, so that only edges pointing backwards along the chromosome are removed. Finally, we keep the component of the reference, verify acyclicity by topological sorting, and replay every haplotype walk on the DAG to obtain its batch of new edges, with the reference as the base graph. \Cref{tab:dag_conversion} reports what the conversion removes on each graph: links by type, vertices and base pairs, and the share of walk steps that use a removed link. To measure the effect on superbubbles, we ran BubbleFinder~\cite{bubblefinder2025} on the original graph and on the DAG and compared the results (Table~\ref{tab:dagsb}). On HPRC release~1 chr22, 98.8\% of the superbubbles of the original graph are unchanged in the DAG, see Table~\ref{tab:dag_vs_original}.

\begin{table}[ht]

\centering

\begin{adjustbox}{max width=\linewidth}
\begin{tabular}{|l|c|c|c|c|c||c|}
\hline
 & \multicolumn{5}{c||}{\textbf{Medium}} & \multicolumn{1}{c|}{\textbf{Large}} \\
\hline
\textbf{Dataset} & \textbf{chr11} & \textbf{chr17} & \textbf{chr18} & \textbf{chr22} & \textbf{chrX} & \textbf{chr22 v2} \\
\hline\hline
\textbf{Input graph} & & & & & & \\
\hline
Segments & 3537605 & 2334393 & 2151620 & 1279333 & 3061656 & 3122495 \\
Links & 4892403 & 3253724 & 2975606 & 1780739 & 4273568 & 4737114 \\
Base pairs & 139541833 & 88434354 & 83133388 & 54036663 & 160780100 & 58941564 \\
Haplotype walks & 743 & 988 & 641 & 511 & 2465 & 1130 \\
Reference paths & 1 & 1 & 1 & 1 & 1 & 1 \\
\hline\hline
\textbf{Orientation} & & & & & & \\
\hline
Segments flipped & 557216 & 395330 & 328719 & 267032 & 523182 & 47050 \\
Segments flipped (\%) & 15.751 & 16.935 & 15.278 & 20.873 & 17.088 & 1.507 \\
Walks reversed & 377 & 480 & 319 & 266 & 1196 & 267 \\
Walks without a reference segment & 38 & 6 & 8 & 0 & 0 & 36 \\
\hline\hline
\textbf{Links removed} & & & & & & \\
\hline
Inversion links & 3507 & 13410 & 16 & 11132 & 5301 & 43692 \\
Inversion links (\%) & 0.072 & 0.412 & 0.001 & 0.625 & 0.124 & 0.922 \\
Self-loops & 0 & 0 & 0 & 0 & 0 & 0 \\
Duplicates merged after orientation & 0 & 0 & 0 & 0 & 0 & 0 \\
Back edges (cycles) & 1 & 1 & 2 & 2 & 1 & 4 \\
Back edges on the reference & 0 & 0 & 0 & 0 & 0 & 0 \\
With small components & 2768 & 1489 & 0 & 929 & 94 & 21002 \\
Total & 6276 & 14900 & 18 & 12063 & 5396 & 64698 \\
Total (\%) & 0.128 & 0.458 & 0.001 & 0.677 & 0.126 & 1.366 \\
\hline\hline
\textbf{Segments removed} & & & & & & \\
\hline
Components before the filter & 1715 & 6540 & 9 & 5457 & 2376 & 18947 \\
Segments & 4066 & 7712 & 8 & 6259 & 2460 & 36847 \\
Segments (\%) & 0.115 & 0.330 & 0.000 & 0.489 & 0.080 & 1.180 \\
Base pairs & 39161 & 82081 & 8 & 109192 & 3540 & 449498 \\
Base pairs (\%) & 0.028 & 0.093 & 0.000 & 0.202 & 0.002 & 0.763 \\
\hline\hline
\textbf{Haplotype walks} & & & & & & \\
\hline
Steps & 200987331 & 126638337 & 116625332 & 67753388 & 138386102 & 630138922 \\
Broken steps & 56808 & 52699 & 99 & 43427 & 36864 & 1056783 \\
Broken steps (\%) & 0.028 & 0.042 & 0.000 & 0.064 & 0.027 & 0.168 \\
Haplotypes with a broken step & 89 & 89 & 73 & 89 & 78 & 463 \\
Batches & 90 & 90 & 90 & 90 & 90 & 464 \\
Links on no walk & 0 & 0 & 0 & 0 & 0 & 0 \\
\hline\hline
\textbf{Output DAG} & & & & & & \\
\hline
Vertices & 3533539 & 2326681 & 2151612 & 1273074 & 3059196 & 3085648 \\
Edges & 4886127 & 3238824 & 2975588 & 1768676 & 4268172 & 4672416 \\
Sources & 7 & 37 & 1 & 18 & 10 & 496 \\
Sinks & 7 & 31 & 3 & 36 & 15 & 520 \\
Acyclic & yes & yes & yes & yes & yes & yes \\
\hline
\end{tabular}
\end{adjustbox}
\caption{What the conversion to a DAG did to the HPRC graphs (medium: release 1, large: release 2).}
\label{tab:dagsb}
\label{tab:dag_conversion}
\end{table}

\begin{table}[ht]
\centering
\begin{adjustbox}{max width=\linewidth}
\begin{tabular}{|l|c|c|c|c|c||c|}
\hline
 & \multicolumn{5}{c||}{\textbf{Medium}} & \multicolumn{1}{c|}{\textbf{Large}} \\
\hline
\textbf{Dataset} & \textbf{chr11} & \textbf{chr17} & \textbf{chr18} & \textbf{chr22} & \textbf{chrX} & \textbf{chr22 v2} \\
\hline
Segments removed & 4066 & 7712 & 8 & 6259 & 2460 & 36847 \\
Links removed & 6276 & 14900 & 18 & 12063 & 5396 & 64698 \\
\hline
OG superbubbles & 1157520 & 761888 & 703207 & 411207 & 998858 & 770703 \\
DAG superbubbles & 1157638 & 767490 & 703214 & 415553 & 1001216 & 781981 \\
In both & 1155215 & 755674 & 703202 & 406456 & 996970 & 754272 \\
Only in OG & 2305 & 6214 & 5 & 4751 & 1888 & 16431 \\
Only in DAG & 2423 & 11816 & 12 & 9097 & 4246 & 27709 \\
Preserved (\%) & 99.80 & 99.18 & 100.00 & 98.84 & 99.81 & 97.87 \\
\hline
Non-trivial superbubbles & 1141101 & 739271 & 689188 & 402283 & 985223 & 719609 \\
In OG, not in DAG & 1242 & 4228 & 19 & 5524 & 1574 & 11332 \\
Non-trivial, only in DAG & 234 & 199 & 6 & 491 & 60 & 1959 \\
\hline
\end{tabular}
\end{adjustbox}
\caption{Superbubbles of the original HPRC graphs (OG, bidirected) and of the converted DAGs (directed), found by BubbleFinder, and our non-trivial superbubbles (an inside vertex): flagged as touched by the conversion (\texttt{dag\_affected}) and only in the DAG.}
\label{tab:dag_vs_original}
\end{table}

\begin{table}[t]
\centering
\renewcommand{\arraystretch}{1.15}
\setlength{\tabcolsep}{5pt}
\begin{tabular}{|m{3.3cm}|c|c|r|r|m{4.6cm}|}
\hline
\textbf{Dataset} & \textbf{Chr.} & \textbf{Haplotypes} & \textbf{Vertices} & \textbf{Edges} & \textbf{Used for} \\
\hline\hline
\multirow{5}{=}{\raggedright\textbf{Small}\newline HPRC assemblies, graphs built with minigraph + minichain}
 & chr11 & 421 & 21,638 & 27,928 & \multirow{5}{=}{\raggedright Edge update and batch update timing of all algorithms; comparison with BubbleGun and BubbleFinder.} \\
\cline{2-5}
 & chr17 & 227 & 17,487 & 21,733 & \\
\cline{2-5}
 & chr18 & 235 & 16,070 & 20,997 & \\
\cline{2-5}
 & chr22 & 108 & 20,194 & 23,944 & \\
\cline{2-5}
 & chrX  & 165 & 22,933 & 31,613 & \\
\hline\hline
\multirow{5}{=}{\raggedright\textbf{Medium}\newline HPRC release~1 (Minigraph-Cactus)}
 & chr11 & 89 & 3,533,539 & 4,886,127 & \multirow{5}{=}{\raggedright Edge update timing (all algorithms on chr22, H1 on every chromosome), batch update timing, effect of the DAG conversion (chr22).} \\
\cline{2-5}
 & chr17 & 89 & 2,326,681 & 3,238,824 & \\
\cline{2-5}
 & chr18 & 89 & 2,151,612 & 2,975,588 & \\
\cline{2-5}
 & chr22 & 89 & 1,273,074 & 1,768,676 & \\
\cline{2-5}
 & chrX  & 89 & 3,059,196 & 4,268,172 & \\
\hline\hline
\raggedright\textbf{Large}\newline HPRC release~2 (Minigraph-Cactus)
 & chr22 & 463 & 3,085,648 & 4,672,416 & \raggedright Edge update timing (H1), Batch update timing. \tabularnewline
\hline
\end{tabular}
\caption{Datasets: number of haplotypes and size of the final DAG (without the artificial source and sink). The small graphs let every algorithm finish; the HPRC graphs test scalability.}
\label{tab:datasets}
\end{table}

\newpage

\section{Detailed Experimental Framework}
\label{apn:expframework}

\subsection{Update models} 

The normalized edge list is provided as input to all the 
superbubble algorithms. 
We focus on:
\begin{enumerate}
    \item The \emph{edge update dynamic model}, 
where superbubbles are maintained under individual edge insertions. 
This setting captures fine-grained pangenome evolution 
and stresses incremental data structures.
\item The \textit{batch update dynamic model}, where superbubbles are maintained under batches of edge insertions, each representing a haplotype. This coarse-grained setting captures the actual pangenome growth and evaluates its dynamic maintenance in practice.
\end{enumerate}
\noindent
Each algorithm is compiled and executed under identical conditions, and evaluation metrics are recorded systematically for performance comparison.

\subsection{Measurements}
\paragraph{Time measurement.} For the external tools (BubbleGun and BubbleFinder), the current graph is written as a GFA file after every update and the tool is run on it from scratch. The time counted is reading and parsing the GFA plus finding the bubbles; Tools writing of its output is not counted. Reading the graph takes about 30--55\% of a tool's time. A tool's total time is the sum over all updates, including the base graph. For our algorithms, the tool-comparison tables report the wall time of the whole program in a build without timers, given an existing edge list (in most cases the mean of 10 runs). The step-by-step tables report the sum of the per-step times measured inside each program (mean of 30 runs on the small graphs, a single run on the medium and large graphs). Any run that would exceed two days is reported as DNF (did not finish).

\paragraph{Memory measurement.} For every program we measure the peak resident memory of the whole process (VmHWM, read from \texttt{/proc/self/status}). For our algorithms it is read just before the program exits, so it covers the whole run; in the memory tables of our algorithms, we subtract the memory the program uses before reading its input (about 3.5\,MB), so the reported value is that of the graph and the algorithm's data structures. The tools' memory is measured in separate runs that are not timed. For BubbleGun, a fresh Python process reads the graph and finds its bubbles at the base graph and after each haplotype, and we keep the largest peak; this includes the Python interpreter (about 13\,MB). For BubbleFinder, we take the peak reported by its \texttt{--report-json} option at the same points, which includes the program and its libraries (about 162\,MB on the small graphs). Since BubbleFinder's memory before reading its input is not stable, the tables comparing the tools with our algorithms report the whole-process peak for every program, with no baseline subtracted. Refer to tables ~\ref{tab:memory_edge}~\ref{tab:memory_batch}~\ref{tab:memory_tools_edge}~\ref{tab:memory_tools_batch} for details.

\newpage
\section{Empirical analysis of approaches to improve the internal data structures}
\label{apn:ExpDS}

We now describe in detail the impact of the approaches to improve the time to maintain the internal data structures.
The superbubble subroutine requires $\min_i[\cdot]$ and $\max_o[\cdot]$ for each vertex in addition to the topological order.

\subsubsection*{Algorithms.}
We compare the following approaches to compute the same while considering edge updates to the graph:

\begin{enumerate}
    \item \texttt{Simple}: Recomputes $\min_i[\cdot],\max_o[\cdot]$ from scratch after each update, in total $O(m^2)$ time. 
    \item \texttt{ExBST}: Maintains BSTs $in_\tau[\cdot],out_\tau[\cdot]$ for each vertex, respectively storing the topological orders of in-neighbors and out-neighbors \textit{explicitly}. For every affected vertex (whose topological order has changed), its topological order is updated for each of its neighbour. Thereafter, $\min_i[\cdot],\max_i[\cdot]$ can be updated efficiently in $O(\log \Delta)$ time per BST. This approach requires $O(m^2\log \Delta)$ total time but is expected to be faster then \textit{Simple} in practice. 
    \item \texttt{ImBST}: Maintaining BSTs $in_\tau[\cdot],out_\tau[\cdot]$ for each vertex, respectively storing the labels of in-neighbors and out-neighbors, ordered by the topological order \textit{implicitly}.
    Thereafter, $\min_i[\cdot],\max_i[\cdot]$ can be updated efficiently in $O(\log \Delta)$ time per BST. This approach requires $O(mn\log \Delta)$ total time. 
    \item \texttt{ImpDS}:
    Maintaining BSTs $in_\tau[\cdot]$ for computing $\min_i[\cdot]$ for each vertex, and maintaining $\max_o[\cdot]$ using the improved approach. It has the same bounds as \texttt{ImBST} but is expected to perform better in practice. 
\end{enumerate}

\subsubsection*{Results.}
\begin{figure}
    \centering
\includegraphics[scale=0.5]{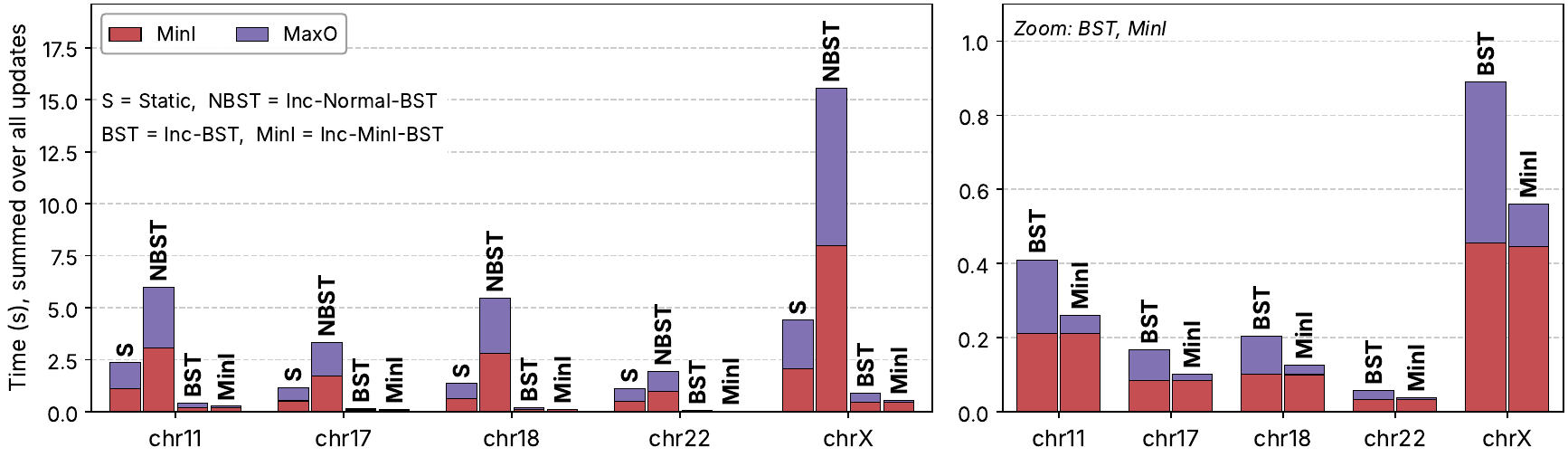}
    \caption{
    Comparing total update time for $\min_i[\cdot]$ and $\max_o[\cdot]$, for all approaches (left) and only \texttt{ImBST,ImpDS} (right).}
    \label{fig:ImpDSCompare}
\end{figure}

We consider the dataset with smaller graphs for evaluation of the above approaches (see \Cref{fig:ImpDSCompare} and Table~\ref{tab:full_time_trees_all}). As expected the \texttt{ExBST} ends up taking more time ($\approx3\times$) than even \texttt{Simple} due to large number of affected vertices, as well as the added complexity of the BST. The relatively better performance for chr22 can be attributed to smaller average degree resulting in smaller BST's. However, using \texttt{ImBST} processing the smaller number of explored vertices the speedup ranges from $\approx 6 \times$, which again is much more for chr22 due to smaller BST's. Finally, the improved approach for MaxO results in much higher speedup $\approx 25$ ($\approx 4\times$ over \texttt{ImBST}) due to its simplicity with respect to BST. 

\begin{observation}
    The impact of different approaches to compute internal datastructures can be summarized as follows:
    \begin{enumerate}
        \item \texttt{ExBST} requires $\approx3\times$ more time than even \texttt{Simple} due to large number of affected vertices.
        \item \texttt{ImBST} reduces the time $\approx6\times$, demonstrating the practical significance in addition to theoretical improvement.
        \item \texttt{ImpDS} further improves \texttt{ImBST} by another $4\times$ time than even \texttt{Simple} due to the complexity of BST. 
    \end{enumerate}
    \label{obs:ds}
\end{observation}

\begin{table}[ht]
\centering
\begin{adjustbox}{max width=\linewidth}
\begin{tabular}{|l|c|c|c|c|c|c||c|c|c|c|c|c|}
\hline
 & \multicolumn{6}{c||}{\textbf{MinI}} & \multicolumn{6}{c|}{\textbf{MaxO}} \\
\hline
\textbf{Dataset} & \textbf{chr11} & \textbf{chr17} & \textbf{chr18} & \textbf{chr22} & \textbf{chrX} & \textbf{Total} & \textbf{chr11} & \textbf{chr17} & \textbf{chr18} & \textbf{chr22} & \textbf{chrX} & \textbf{Total} \\
\hline\hline
\texttt{Simple} & 1.1018 & 0.5493 & 0.6358 & 0.5246 & 2.0403 & 4.8518 & 1.2356 & 0.6096 & 0.7164 & 0.5887 & 2.3513 & 5.5017 \\
\hline
\texttt{ExBST} & 3.0873 & 1.6957 & 2.8105 & 0.9843 & 7.9776 & 16.5553 & 2.9207 & 1.6119 & 2.6335 & 0.9399 & 7.5813 & 15.6872 \\
Speedup & 0.36 & 0.32 & 0.23 & 0.53 & 0.26 & 0.29 & 0.42 & 0.38 & 0.27 & 0.63 & 0.31 & 0.35 \\
\hline
\texttt{ImBST} & 0.2114 & 0.0848 & 0.1043 & 0.0282 & 0.4541 & 0.8827 & 0.1982 & 0.0809 & 0.0994 & 0.0277 & 0.4344 & 0.8406 \\
Speedup & 5.21 & 6.48 & 6.10 & 18.61 & 4.49 & 5.50 & 6.23 & 7.53 & 7.21 & 21.29 & 5.41 & 6.55 \\
\hline
\texttt{ImpDS} & 0.2095 & 0.0830 & 0.1029 & 0.0275 & 0.4427 & 0.8656 & 0.0497 & 0.0196 & 0.0252 & 0.0058 & 0.1127 & 0.2131 \\
Speedup & 5.26 & 6.62 & 6.18 & 19.06 & 4.61 & 5.60 & 24.85 & 31.04 & 28.43 & 100.81 & 20.86 & 25.81 \\
\hline
\end{tabular}
\end{adjustbox}
\caption{Time (s) to maintain MinI and MaxO under edge updates on the small datasets, with speedup wrt \texttt{Simple}.}
\label{tab:full_time_trees_all}
\end{table}

\newpage

\section{Edges where nothing changes}
\label{apn:noChange}
The percentage of edges in which the DFS, topological, minI, maxO do not change is less than $1\%$ as described in the table~\ref{tab:no_change_edges}. This would have been the easiest first step but unfortunately very few cases exist in real dataset so it wouldn't have any impact.
\begin{table}[ht]
\centering
\begin{adjustbox}{max width=\linewidth}
\begin{tabular}{|l|c|c|c|c|c|c||c|c|c|c|c|c|}
\hline
 & \multicolumn{6}{c||}{\textbf{Small}} & \multicolumn{6}{c|}{\textbf{Medium}} \\
\hline
\textbf{Dataset} & \textbf{chr11} & \textbf{chr17} & \textbf{chr18} & \textbf{chr22} & \textbf{chrX} & \textbf{Total} & \textbf{chr11} & \textbf{chr17} & \textbf{chr18} & \textbf{chr22} & \textbf{chrX} & \textbf{Total} \\
\hline\hline
Inserted edges & 12500 & 8659 & 10189 & 7623 & 21612 & 60583 & 2680038 & 1857839 & 1678381 & 1028578 & 2424756 & 9669592 \\
\hline
Edges with no change & 0 & 0 & 2 & 1 & 2 & 5 & 1286 & 1125 & 868 & 694 & 1376 & 5349 \\
\hline
Percentage (\%) & 0.000 & 0.000 & 0.020 & 0.013 & 0.009 & 0.008 & 0.048 & 0.061 & 0.052 & 0.067 & 0.057 & 0.055 \\
\hline
\end{tabular}
\end{adjustbox}
\caption{Inserted edges that change none of the DFS tree, the topological order, minI and maxO, per edge update.}
\label{tab:no_change_edges}
\end{table}

\section{Omitted Tables}
\label{apn:plots}

\newpage
\begin{table}[ht]
\centering
\begin{adjustbox}{max width=\linewidth}
\begin{tabular}{|l|c|c|c|c|c|c||c|c|c|c|c|c||c|}
\hline
 & \multicolumn{6}{c||}{\textbf{Small}} & \multicolumn{6}{c||}{\textbf{Medium}} & \multicolumn{1}{c|}{\textbf{Large}} \\
\hline
\textbf{Dataset} & \textbf{chr11} & \textbf{chr17} & \textbf{chr18} & \textbf{chr22} & \textbf{chrX} & \textbf{Total} & \textbf{chr11} & \textbf{chr17} & \textbf{chr18} & \textbf{chr22} & \textbf{chrX} & \textbf{Total} & \textbf{chr22 v2} \\
\hline\hline
\textbf{Init} & & & & & & & & & & & & & \\
\hline
\texttt{Simple} & 0.9351 & 0.5314 & 0.5206 & 0.5904 & 1.6595 & 4.2371 & DNF & DNF & DNF & 20819.8587 & DNF & DNF & DNF \\
\hline
\texttt{ImpDFS} & 0.8097 & 0.4819 & 0.4681 & 0.5416 & 1.2124 & 3.5137 & DNF & DNF & DNF & 9.3454 & DNF & DNF & DNF \\
Speedup & 1.15 & 1.10 & 1.11 & 1.09 & 1.37 & 1.21 & - & - & - & 2227.82 & - & - & - \\
\hline
\texttt{ImpDS} & 0.8403 & 0.4918 & 0.5311 & 0.5480 & 1.2399 & 3.6511 & DNF & - & 28822.9377 & 6963.5647 & DNF & DNF & DNF \\
Speedup & 1.11 & 1.08 & 0.98 & 1.08 & 1.34 & 1.16 & - & - & - & 2.99 & - & - & - \\
\hline
\texttt{ImpSB} & 0.0145 & 0.0103 & 0.0110 & 0.0090 & 0.0231 & 0.0679 & 9.5104 & 5.5635 & 5.1632 & 2.6370 & 8.3262 & 31.2004 & 8.6797 \\
Speedup & 64.65 & 51.82 & 47.31 & 65.34 & 71.87 & 62.45 & - & - & - & 7895.16 & - & - & - \\
\hline\hline
\textbf{DFS} & & & & & & & & & & & & & \\
\hline
\texttt{simple} & 2.6567 & 1.4628 & 1.5748 & 1.5636 & 4.6803 & 11.9382 & DNF & DNF & DNF & 47669.1251 & DNF & DNF & DNF \\
\hline
\texttt{ImpDFS} & 0.0386 & 0.0187 & 0.0221 & 0.0081 & 0.0813 & 0.1687 & DNF & DNF & DNF & 3.1559 & DNF & DNF & DNF \\
Speedup & 68.90 & 78.43 & 71.29 & 192.97 & 57.60 & 70.78 & - & - & - & 15104.82 & - & - & - \\
\hline
\texttt{ImpDS} & 0.0440 & 0.0211 & 0.0253 & 0.0093 & 0.0924 & 0.1922 & DNF & - & 0.9788 & 1.3684 & DNF & DNF & DNF \\
Speedup & 60.41 & 69.23 & 62.18 & 167.77 & 50.64 & 62.12 & - & - & - & 34835.47 & - & - & - \\
\hline
\texttt{ImpSB} & 0.0422 & 0.0201 & 0.0240 & 0.0087 & 0.0860 & 0.1810 & 7.5066 & 17.7577 & 0.7142 & 1.1640 & 2.9505 & 30.0931 & 15.8847 \\
Speedup & 62.94 & 72.90 & 65.67 & 180.18 & 54.39 & 65.96 & - & - & - & 40951.45 & - & - & - \\
\hline\hline
\textbf{Top. Order} & & & & & & & & & & & & & \\
\hline
\texttt{simple} & 0.1344 & 0.0773 & 0.0806 & 0.0813 & 0.2134 & 0.5870 & DNF & DNF & DNF & 813.2768 & DNF & DNF & DNF \\
\hline
\texttt{ImpDFS} & 0.0455 & 0.0268 & 0.0473 & 0.0138 & 0.1141 & 0.2476 & DNF & DNF & DNF & 1039.8287 & DNF & DNF & DNF \\
Speedup & 2.95 & 2.88 & 1.70 & 5.89 & 1.87 & 2.37 & - & - & - & 0.78 & - & - & - \\
\hline
\texttt{ImpDS} & 0.0487 & 0.0312 & 0.0552 & 0.0153 & 0.1214 & 0.2717 & DNF & - & 2064.1832 & 645.5906 & DNF & DNF & DNF \\
Speedup & 2.76 & 2.48 & 1.46 & 5.32 & 1.76 & 2.16 & - & - & - & 1.26 & - & - & - \\
\hline
\texttt{ImpSB} & 0.0481 & 0.0304 & 0.0531 & 0.0155 & 0.1188 & 0.2660 & 4848.4995 & 2031.2920 & 1734.0370 & 571.9532 & 3415.3598 & 12601.1415 & 1856.2899 \\
Speedup & 2.79 & 2.54 & 1.52 & 5.23 & 1.80 & 2.21 & - & - & - & 1.42 & - & - & - \\
\hline\hline
\textbf{MinI} & & & & & & & & & & & & & \\
\hline
\texttt{Simple} & 1.1018 & 0.5493 & 0.6358 & 0.5246 & 2.0403 & 4.8518 & DNF & DNF & DNF & 28689.6693 & DNF & DNF & DNF \\
\hline
\texttt{ImpDFS} & 1.0906 & 0.5508 & 0.6324 & 0.5242 & 1.9943 & 4.7923 & DNF & DNF & DNF & 30757.4914 & DNF & DNF & DNF \\
Speedup & 1.01 & 1.00 & 1.01 & 1.00 & 1.02 & 1.01 & - & - & - & 0.93 & - & - & - \\
\hline
\texttt{ImpDS} & 0.2095 & 0.0830 & 0.1029 & 0.0275 & 0.4427 & 0.8656 & DNF & - & 3.8926 & 5.6546 & DNF & DNF & DNF \\
Speedup & 5.26 & 6.62 & 6.18 & 19.06 & 4.61 & 5.60 & - & - & - & 5073.73 & - & - & - \\
\hline
\texttt{ImpSB} & 0.2062 & 0.0821 & 0.1022 & 0.0274 & 0.4375 & 0.8553 & 23.6230 & 55.2212 & 2.8750 & 5.2460 & 15.6324 & 102.5975 & 89.6291 \\
Speedup & 5.34 & 6.69 & 6.22 & 19.15 & 4.66 & 5.67 & - & - & - & 5468.90 & - & - & - \\
\hline\hline
\textbf{MaxO} & & & & & & & & & & & & & \\
\hline
\texttt{Simple} & 1.2356 & 0.6096 & 0.7164 & 0.5887 & 2.3513 & 5.5016 & DNF & DNF & DNF & 29803.3122 & DNF & DNF & DNF \\
\hline
\texttt{ImpDFS} & 1.2281 & 0.6219 & 0.7206 & 0.5937 & 2.2727 & 5.4370 & DNF & DNF & DNF & 30274.1594 & DNF & DNF & DNF \\
Speedup & 1.01 & 0.98 & 0.99 & 0.99 & 1.03 & 1.01 & - & - & - & 0.98 & - & - & - \\
\hline
\texttt{ImpDS} & 0.0497 & 0.0196 & 0.0252 & 0.0058 & 0.1127 & 0.2131 & DNF & - & 0.9282 & 0.9943 & DNF & DNF & DNF \\
Speedup & 24.85 & 31.04 & 28.43 & 100.81 & 20.86 & 25.81 & - & - & - & 29972.69 & - & - & - \\
\hline
\texttt{ImpSB} & 0.0486 & 0.0193 & 0.0248 & 0.0058 & 0.1105 & 0.2090 & 4.9827 & 10.5394 & 0.6573 & 0.8662 & 2.4951 & 19.5408 & 11.9633 \\
Speedup & 25.40 & 31.65 & 28.86 & 102.02 & 21.28 & 26.33 & - & - & - & 34406.61 & - & - & - \\
\hline\hline
\textbf{SBCompute} & & & & & & & & & & & & & \\
\hline
\texttt{Simple} & 4.2242 & 2.3562 & 2.5064 & 2.3983 & 7.4687 & 18.9538 & DNF & DNF & DNF & 37352.7837 & DNF & DNF & DNF \\
\hline
\texttt{ImpDFS} & 3.8801 & 2.1256 & 2.3312 & 2.1926 & 6.6720 & 17.2016 & DNF & DNF & DNF & 32569.1392 & DNF & DNF & DNF \\
Speedup & 1.09 & 1.11 & 1.08 & 1.09 & 1.12 & 1.10 & - & - & - & 1.15 & - & - & - \\
\hline
\texttt{ImpDS} & 3.6735 & 1.9949 & 2.1075 & 2.0702 & 6.1520 & 15.9980 & DNF & - & 87597.5834 & 25090.8081 & DNF & DNF & DNF \\
Speedup & 1.15 & 1.18 & 1.19 & 1.16 & 1.21 & 1.18 & - & - & - & 1.49 & - & - & - \\
\hline
\texttt{ImpSB} & 1.1798 & 0.5930 & 0.6130 & 0.6018 & 1.8255 & 4.8132 & 52044.7675 & 21550.1346 & 18069.3837 & 5932.9917 & 37332.0916 & 134929.3691 & 33323.7920 \\
Speedup & 3.58 & 3.97 & 4.09 & 3.99 & 4.09 & 3.94 & - & - & - & 6.30 & - & - & - \\
\hline\hline
\textbf{Total} & & & & & & & & & & & & & \\
\hline
\texttt{Simple} & 10.2885 & 5.5867 & 6.0345 & 5.7467 & 18.4135 & 46.0699 & DNF & DNF & DNF & 165148.0257 & DNF & DNF & DNF \\
\hline
\texttt{ImpDFS} & 7.0927 & 3.8256 & 4.2218 & 3.8741 & 12.3473 & 31.3616 & DNF & DNF & DNF & 94653.1200 & DNF & DNF & DNF \\
Speedup & 1.45 & 1.46 & 1.43 & 1.48 & 1.49 & 1.47 & - & - & - & 1.74 & - & - & - \\
\hline
\texttt{ImpDS} & 4.8673 & 2.6425 & 2.8484 & 2.6769 & 8.1637 & 21.1989 & DNF & - & 118490.5038 & 32707.9807 & DNF & DNF & DNF \\
Speedup & 2.11 & 2.11 & 2.12 & 2.15 & 2.26 & 2.17 & - & - & - & 5.05 & - & - & - \\
\hline
\texttt{ImpSB} & 1.5410 & 0.7559 & 0.8293 & 0.6689 & 2.6053 & 6.4005 & 56938.8897 & 23670.5084 & 19812.8305 & 6514.8581 & 40776.8556 & 147713.9423 & 35306.2386 \\
Speedup & 6.68 & 7.39 & 7.28 & 8.59 & 7.07 & 7.20 & - & - & - & 25.35 & - & - & - \\
\hline
\end{tabular}
\end{adjustbox}
\caption{Detailed time comparison across datasets divided by components for different algorithms for edge updates.}
\label{tab:full_time_edge}
\end{table}

\begin{table}[ht]
\centering
\begin{adjustbox}{max width=\linewidth}
\begin{tabular}{|l|c|c|c|c|c||c|c|c|c|c||c|}
\hline
 & \multicolumn{5}{c||}{\textbf{Small}} & \multicolumn{5}{c||}{\textbf{Medium}} & \multicolumn{1}{c|}{\textbf{Large}} \\
\hline
\textbf{Dataset} & \textbf{chr11} & \textbf{chr17} & \textbf{chr18} & \textbf{chr22} & \textbf{chrX} & \textbf{chr11} & \textbf{chr17} & \textbf{chr18} & \textbf{chr22} & \textbf{chrX} & \textbf{chr22 v2} \\
\hline\hline
\texttt{Simple} & 7.6 & 6.4 & 5.5 & 7.4 & 7.8 & DNF & DNF & DNF & 408.2 & DNF & DNF \\
\hline
\texttt{ImpDFS} & 7.7 & 6.4 & 5.6 & 7.3 & 7.9 & DNF & DNF & DNF & 421.3 & DNF & DNF \\
Ratio & 1.02 & 1.01 & 1.01 & 0.99 & 1.01 & - & - & - & 1.03 & - & - \\
\hline
\texttt{ImpDS} & 10.5 & 8.5 & 7.6 & 9.6 & 10.9 & DNF & 1074.6 & 1074.6 & 574.2 & DNF & DNF \\
Ratio & 1.39 & 1.34 & 1.38 & 1.31 & 1.40 & - & - & - & 1.41 & - & - \\
\hline
\texttt{ImpSB} & 11.0 & 9.0 & 7.9 & 10.2 & 11.6 & 1674.0 & 1123.8 & 1114.9 & 609.8 & 1460.0 & 1528.4 \\
Ratio & 1.45 & 1.42 & 1.43 & 1.38 & 1.49 & - & - & - & 1.49 & - & - \\
\hline
\end{tabular}
\end{adjustbox}
\caption{Comparison of peak memory (MB) of the algorithms for edge updates.}
\label{tab:memory_edge}
\end{table}

\begin{table}[ht]
\centering
\begin{adjustbox}{max width=\linewidth}
\begin{tabular}{|l|c|c|c|c|c|}
\hline
 & \multicolumn{5}{c|}{\textbf{Small}} \\
\hline
\textbf{Dataset} & \textbf{chr11} & \textbf{chr17} & \textbf{chr18} & \textbf{chr22} & \textbf{chrX} \\
\hline\hline
\texttt{BubbleGun} & 167.6 & 113.9 & 109.3 & 85.7 & 149.8 \\
\hline
\texttt{BubbleFinder} & 190.5 & 162.3 & 162.3 & 162.3 & 170.0 \\
Ratio & 1.14 & 1.42 & 1.48 & 1.89 & 1.13 \\
\hline
\texttt{Simple} & 11.0 & 9.8 & 9.0 & 10.8 & 11.3 \\
Ratio & 0.07 & 0.09 & 0.08 & 0.13 & 0.08 \\
\hline
\texttt{ImpDFS} & 11.1 & 9.9 & 9.1 & 10.8 & 11.4 \\
Ratio & 0.07 & 0.09 & 0.08 & 0.13 & 0.08 \\
\hline
\texttt{ImpDS} & 13.9 & 12.0 & 11.1 & 13.1 & 14.4 \\
Ratio & 0.08 & 0.11 & 0.10 & 0.15 & 0.10 \\
\hline
\texttt{ImpSB} & 14.5 & 12.5 & 11.4 & 13.6 & 15.1 \\
Ratio & 0.09 & 0.11 & 0.10 & 0.16 & 0.10 \\
\hline
\end{tabular}
\end{adjustbox}
\caption{Comparison of peak memory (MB) of the external tools and our algorithms for edge updates.}
\label{tab:memory_tools_edge}
\end{table}

\begin{table}[p]
\centering
\begin{adjustbox}{max width=\linewidth}
\begin{tabular}{|l|c|c|c|c|c|c||c|c|c|c|c|c||c|}
\hline
 & \multicolumn{6}{c||}{\textbf{Small}} & \multicolumn{6}{c||}{\textbf{Medium}} & \multicolumn{1}{c|}{\textbf{Large}} \\
\hline
\textbf{Dataset} & \textbf{chr11} & \textbf{chr17} & \textbf{chr18} & \textbf{chr22} & \textbf{chrX} & \textbf{Total} & \textbf{chr11} & \textbf{chr17} & \textbf{chr18} & \textbf{chr22} & \textbf{chrX} & \textbf{Total} & \textbf{chr22 v2} \\
\hline\hline
\textbf{Init} & & & & & & & & & & & & & \\
\hline
\texttt{Simple} & 0.0427 & 0.0231 & 0.0220 & 0.0166 & 0.0314 & 0.1358 & 6.6061 & 4.4090 & 4.0570 & 2.3127 & 5.6381 & 23.0229 & 10.1753 \\
\hline
\texttt{ImpSBEdge} & 0.0154 & 0.0107 & 0.0117 & 0.0092 & 0.0251 & 0.0721 & 5.8358 & 3.9958 & 3.6028 & 2.0799 & 5.2587 & 20.7730 & 6.6036 \\
Speedup & 2.78 & 2.15 & 1.88 & 1.81 & 1.25 & 1.88 & 1.13 & 1.10 & 1.13 & 1.11 & 1.07 & 1.11 & 1.54 \\
\hline
\texttt{ImpDFS} & 0.0440 & 0.0249 & 0.0237 & 0.0180 & 0.0361 & 0.1468 & 7.8441 & 5.3368 & 4.8936 & 3.3094 & 6.9520 & 28.3360 & 16.1143 \\
Speedup & 0.97 & 0.93 & 0.93 & 0.92 & 0.87 & 0.93 & 0.84 & 0.83 & 0.83 & 0.70 & 0.81 & 0.81 & 0.63 \\
\hline
\texttt{ImpDS} & 0.0469 & 0.0262 & 0.0246 & 0.0189 & 0.0391 & 0.1557 & 7.8888 & 6.0048 & 5.2256 & 3.2034 & 7.2907 & 29.6133 & 16.3238 \\
Speedup & 0.91 & 0.88 & 0.90 & 0.88 & 0.80 & 0.87 & 0.84 & 0.73 & 0.78 & 0.72 & 0.77 & 0.78 & 0.62 \\
\hline
\texttt{ImpSB} & 0.0150 & 0.0107 & 0.0114 & 0.0092 & 0.0248 & 0.0710 & 6.6056 & 4.5766 & 3.9954 & 2.2269 & 6.1161 & 23.5206 & 7.1959 \\
Speedup & 2.85 & 2.16 & 1.93 & 1.81 & 1.27 & 1.91 & 1.00 & 0.96 & 1.02 & 1.04 & 0.92 & 0.98 & 1.41 \\
\hline\hline
\textbf{DFS} & & & & & & & & & & & & & \\
\hline
\texttt{Simple} & 0.1378 & 0.0579 & 0.0595 & 0.0344 & 0.0614 & 0.3512 & 10.0217 & 6.5530 & 5.9274 & 3.3899 & 8.4241 & 34.3160 & 46.8064 \\
\hline
\texttt{ImpSBEdge} & 0.0598 & 0.0267 & 0.0323 & 0.0116 & 0.1154 & 0.2457 & 7.1799 & 15.4386 & 0.5620 & 0.9784 & 2.7770 & 26.9360 & 19.2089 \\
Speedup & 2.31 & 2.17 & 1.84 & 2.96 & 0.53 & 1.43 & 1.40 & 0.42 & 10.55 & 3.46 & 3.03 & 1.27 & 2.44 \\
\hline
\texttt{ImpDFS} & 0.0025 & 0.0004 & 0.0006 & 0.0012 & 0.0031 & 0.0079 & 2.2854 & 1.1382 & 0.8232 & 0.7959 & 2.3104 & 7.3532 & 7.3966 \\
Speedup & 54.72 & 141.96 & 103.90 & 28.26 & 19.54 & 44.66 & 4.39 & 5.76 & 7.20 & 4.26 & 3.65 & 4.67 & 6.33 \\
\hline
\texttt{ImpDS} & 0.0040 & 0.0005 & 0.0006 & 0.0016 & 0.0043 & 0.0111 & 2.4181 & 1.2343 & 0.8998 & 0.8179 & 2.4737 & 7.8438 & 7.5496 \\
Speedup & 34.30 & 127.30 & 92.45 & 20.94 & 14.18 & 31.65 & 4.14 & 5.31 & 6.59 & 4.14 & 3.41 & 4.37 & 6.20 \\
\hline

\texttt{ImpSB} & 0.0023 & 0.0003 & 0.0004 & 0.0010 & 0.0024 & 0.0064 & 2.6580 & 1.2581 & 0.9309 & 0.7349 & 2.6660 & 8.2480 & 6.6553 \\
Speedup & 61.21 & 197.01 & 144.16 & 33.03 & 25.37 & 54.67 & 3.77 & 5.21 & 6.37 & 4.61 & 3.16 & 4.16 & 7.03 \\
\hline\hline
\textbf{Top. Order} & & & & & & & & & & & & & \\
\hline
\texttt{Simple} & 0.0055 & 0.0024 & 0.0023 & 0.0014 & 0.0023 & 0.0138 & 0.2793 & 0.1893 & 0.1662 & 0.0966 & 0.2317 & 0.9632 & 1.1698 \\
\hline
\texttt{ImpSBEdge} & 0.0532 & 0.0334 & 0.0591 & 0.0166 & 0.1311 & 0.2933 & 4039.6122 & 1617.6896 & 1299.8329 & 475.8177 & 2853.9794 & 10286.9317 & 1709.6983 \\
Speedup & 0.10 & 0.07 & 0.04 & 0.08 & 0.02 & 0.05 & 0.00 & 0.00 & 0.00 & 0.00 & 0.00 & 0.00 & 0.00 \\
\hline
\texttt{ImpBST} & 0.0050 & 0.0022 & 0.0031 & 0.0015 & 0.0048 & 0.0165 & 1.8437 & 1.2402 & 1.0545 & 0.7076 & 1.3485 & 6.1946 & 5.9716 \\
Speedup & 1.09 & 1.09 & 0.76 & 0.94 & 0.48 & 0.84 & 0.15 & 0.15 & 0.16 & 0.14 & 0.17 & 0.16 & 0.20 \\
\hline
\texttt{ImpDS} & 0.0051 & 0.0023 & 0.0032 & 0.0016 & 0.0052 & 0.0172 & 1.9202 & 1.3824 & 1.1416 & 0.7097 & 1.3744 & 6.5282 & 5.8792 \\
Speedup & 1.07 & 1.06 & 0.74 & 0.89 & 0.44 & 0.80 & 0.15 & 0.14 & 0.15 & 0.14 & 0.17 & 0.15 & 0.20 \\
\hline

\texttt{ImpSB} & 0.0048 & 0.0021 & 0.0029 & 0.0014 & 0.0044 & 0.0157 & 1.9627 & 1.3139 & 1.0820 & 0.5803 & 1.4632 & 6.4020 & 4.4540 \\
Speedup & 1.13 & 1.15 & 0.79 & 0.98 & 0.51 & 0.88 & 0.14 & 0.14 & 0.15 & 0.17 & 0.16 & 0.15 & 0.26 \\
\hline
\end{tabular}
\end{adjustbox}
\caption{
Detailed time comparison across datasets divided by components for different algorithms for batch updates. First we show for Init, DFS, TopO, remaining are shown in the following table.
}
\label{tab:full_time_batch}
\end{table}

\clearpage

\begin{table}[p]
\ContinuedFloat
\centering
\begin{adjustbox}{max width=\linewidth}
\begin{tabular}{|l|c|c|c|c|c|c||c|c|c|c|c|c||c|}
\hline
 & \multicolumn{6}{c||}{\textbf{Small}} & \multicolumn{6}{c||}{\textbf{Medium}} & \multicolumn{1}{c|}{\textbf{Large}} \\
\hline
\textbf{Dataset} & \textbf{chr11} & \textbf{chr17} & \textbf{chr18} & \textbf{chr22} & \textbf{chrX} & \textbf{Total} & \textbf{chr11} & \textbf{chr17} & \textbf{chr18} & \textbf{chr22} & \textbf{chrX} & \textbf{Total} & \textbf{chr22 v2} \\
\hline\hline
\textbf{MinI} & & & & & & & & & & & & & \\
\hline
\texttt{Simple} & 0.0557 & 0.0219 & 0.0244 & 0.0111 & 0.0276 & 0.1407 & 8.3563 & 5.1954 & 4.5944 & 2.6587 & 6.8264 & 27.6312 & 43.5894 \\
\hline
\texttt{ImpSBh1} & 0.2520 & 0.0966 & 0.1219 & 0.0327 & 0.5281 & 1.0314 & 22.7179 & 52.6825 & 2.3131 & 4.7065 & 14.8616 & 97.2816 & 98.6782 \\
Speedup & 0.22 & 0.23 & 0.20 & 0.34 & 0.05 & 0.14 & 0.37 & 0.10 & 1.99 & 0.56 & 0.46 & 0.28 & 0.44 \\
\hline
\texttt{ImpDFS} & 0.0507 & 0.0200 & 0.0222 & 0.0102 & 0.0266 & 0.1296 & 6.8071 & 4.5430 & 4.0639 & 2.8440 & 5.7708 & 24.0289 & 41.1831 \\
Speedup & 1.10 & 1.10 & 1.10 & 1.09 & 1.04 & 1.09 & 1.23 & 1.14 & 1.13 & 0.93 & 1.18 & 1.15 & 1.06 \\
\hline
\texttt{ImpDS} & 0.0095 & 0.0012 & 0.0019 & 0.0033 & 0.0099 & 0.0258 & 3.8205 & 2.1303 & 1.0865 & 1.1036 & 4.5055 & 12.6464 & 12.0560 \\
Speedup & 5.86 & 18.26 & 12.74 & 3.38 & 2.78 & 5.45 & 2.19 & 2.44 & 4.23 & 2.41 & 1.52 & 2.18 & 3.62 \\
\hline

\texttt{ImpSB} & 0.0066 & 0.0008 & 0.0012 & 0.0024 & 0.0064 & 0.0173 & 4.2607 & 2.1742 & 1.1364 & 0.9964 & 4.9738 & 13.5416 & 11.2380 \\
Speedup & 8.44 & 28.96 & 19.93 & 4.71 & 4.31 & 8.11 & 1.96 & 2.39 & 4.04 & 2.67 & 1.37 & 2.04 & 3.88 \\
\hline\hline
\textbf{MaxO} & & & & & & & & & & & & & \\
\hline
\texttt{Simple} & 0.0617 & 0.0244 & 0.0276 & 0.0124 & 0.0311 & 0.1571 & 7.6066 & 4.6297 & 4.1292 & 2.0735 & 6.0711 & 24.5101 & 39.3704 \\
\hline
\texttt{ImpSBEdge} & 0.0590 & 0.0226 & 0.0293 & 0.0071 & 0.1314 & 0.2495 & 4.6175 & 9.8275 & 0.4947 & 0.7721 & 2.2196 & 17.9314 & 13.2306 \\
Speedup & 1.04 & 1.08 & 0.94 & 1.74 & 0.24 & 0.63 & 1.65 & 0.47 & 8.35 & 2.69 & 2.74 & 1.37 & 2.98 \\
\hline
\texttt{ImpDFS} & 0.0589 & 0.0234 & 0.0262 & 0.0119 & 0.0301 & 0.1505 & 6.7182 & 4.4455 & 4.0771 & 2.7934 & 5.6658 & 23.7001 & 45.7720 \\
Speedup & 1.05 & 1.04 & 1.05 & 1.04 & 1.03 & 1.04 & 1.13 & 1.04 & 1.01 & 0.74 & 1.07 & 1.03 & 0.86 \\
\hline
\texttt{ImpDS} & 0.0010 & 0.0001 & 0.0001 & 0.0004 & 0.0011 & 0.0029 & 1.0152 & 0.4072 & 0.3154 & 0.2913 & 1.1050 & 3.1342 & 2.3301 \\
Speedup & 58.72 & 227.69 & 188.06 & 28.17 & 27.86 & 54.96 & 7.49 & 11.37 & 13.09 & 7.12 & 5.49 & 7.82 & 16.90 \\

\texttt{ImpSB} & 0.0005 & 0.0001 & 0.0001 & 0.0003 & 0.0005 & 0.0015 & 1.1913 & 0.4221 & 0.3388 & 0.2633 & 1.2463 & 3.4618 & 2.1434 \\
Speedup & 118.34 & 399.39 & 337.13 & 40.02 & 60.15 & 105.45 & 6.39 & 10.97 & 12.19 & 7.88 & 4.87 & 7.08 & 18.37 \\
\hline\hline
\textbf{SBCompute} & & & & & & & & & & & & & \\
\hline
\texttt{Simple} & 0.1755 & 0.0747 & 0.0742 & 0.0426 & 0.0764 & 0.4434 & 5.5420 & 3.6607 & 3.3132 & 1.9281 & 4.7931 & 19.2371 & 24.4849 \\
\hline
\texttt{ImpSBEdge} & 0.1064 & 0.0450 & 0.0451 & 0.0259 & 0.0552 & 0.2776 & 4.1113 & 2.6471 & 2.3900 & 1.3759 & 3.4860 & 14.0102 & 18.0044 \\
Speedup & 1.65 & 1.66 & 1.64 & 1.64 & 1.38 & 1.60 & 1.35 & 1.38 & 1.39 & 1.40 & 1.37 & 1.37 & 1.36 \\
\hline
\texttt{ImpDFS} & 0.1546 & 0.0661 & 0.0659 & 0.0367 & 0.0698 & 0.3931 & 5.4167 & 3.6671 & 3.2559 & 2.0017 & 4.7630 & 19.1043 & 28.1192 \\
Speedup & 1.14 & 1.13 & 1.13 & 1.16 & 1.10 & 1.13 & 1.02 & 1.00 & 1.02 & 0.96 & 1.01 & 1.01 & 0.87 \\
\hline
\texttt{ImpDS} & 0.1500 & 0.0646 & 0.0633 & 0.0367 & 0.0687 & 0.3834 & 5.5460 & 3.8035 & 3.2814 & 1.9957 & 4.6433 & 19.2699 & 27.6171 \\
Speedup & 1.17 & 1.16 & 1.17 & 1.16 & 1.11 & 1.16 & 1.00 & 0.96 & 1.01 & 0.97 & 1.03 & 1.00 & 0.89 \\
\hline

\texttt{ImpSB} & 0.0064 & 0.0048 & 0.0046 & 0.0043 & 0.0099 & 0.0300 & 3.7514 & 3.2300 & 2.1850 & 1.4134 & 4.3455 & 14.9252 & 6.4878 \\
Speedup & 27.32 & 15.56 & 16.29 & 9.90 & 7.71 & 14.79 & 1.48 & 1.13 & 1.52 & 1.36 & 1.10 & 1.29 & 3.77 \\
\hline\hline
\textbf{Total} & & & & & & & & & & & & & \\
\hline
\texttt{Simple} & 0.4788 & 0.2044 & 0.2102 & 0.1185 & 0.2302 & 1.2421 & 38.4120 & 24.6370 & 22.1873 & 12.4596 & 31.9846 & 129.6805 & 165.5963 \\
\hline
\texttt{ImpSBEdge} & 0.5458 & 0.2351 & 0.2995 & 0.1031 & 0.9863 & 2.1697 & 4084.0745 & 1702.2813 & 1309.1954 & 485.7303 & 2882.5828 & 10463.8644 & 1865.4228 \\
Speedup & 0.88 & 0.87 & 0.70 & 1.15 & 0.23 & 0.57 & 0.01 & 0.01 & 0.02 & 0.03 & 0.01 & 0.01 & 0.09 \\
\hline
\texttt{ImpDFS} & 0.3158 & 0.1369 & 0.1416 & 0.0796 & 0.1705 & 0.8444 & 30.9153 & 20.3709 & 18.1683 & 12.4520 & 26.8106 & 108.7170 & 144.5569 \\
Speedup & 1.52 & 1.49 & 1.48 & 1.49 & 1.35 & 1.47 & 1.24 & 1.21 & 1.22 & 1.00 & 1.19 & 1.19 & 1.15 \\
\hline
\texttt{ImpDS} & 0.2167 & 0.0949 & 0.0938 & 0.0625 & 0.1284 & 0.5962 & 22.6089 & 14.9626 & 11.9503 & 8.1216 & 21.3926 & 79.0359 & 71.7558 \\
Speedup & 2.21 & 2.15 & 2.24 & 1.90 & 1.79 & 2.08 & 1.70 & 1.65 & 1.86 & 1.53 & 1.50 & 1.64 & 2.31 \\
\hline

\texttt{ImpSB} & 0.0357 & 0.0187 & 0.0207 & 0.0186 & 0.0485 & 0.1422 & 20.4297 & 12.9749 & 9.6686 & 6.2151 & 20.8110 & 70.0994 & 38.1742 \\
Speedup & 13.43 & 10.91 & 10.16 & 6.36 & 4.75 & 8.74 & 1.88 & 1.90 & 2.29 & 2.00 & 1.54 & 1.85 & 4.34 \\
\hline
\end{tabular}
\end{adjustbox}
\caption[]{
Detailed time comparison across datasets divided by components for different algorithms for batch updates. Continued from previous, we now show for MinI, MaxO, SB, and Total.
}
\label{tab:full_time_batch_b}
\end{table}

\begin{table}[ht]
\centering
\begin{adjustbox}{max width=\linewidth}
\begin{tabular}{|l|c|c|c|c|c||c|c|c|c|c||c|}
\hline
 & \multicolumn{5}{c||}{\textbf{Small}} & \multicolumn{5}{c||}{\textbf{Medium}} & \multicolumn{1}{c|}{\textbf{Large}} \\
\hline
\textbf{Dataset} & \textbf{chr11} & \textbf{chr17} & \textbf{chr18} & \textbf{chr22} & \textbf{chrX} & \textbf{chr11} & \textbf{chr17} & \textbf{chr18} & \textbf{chr22} & \textbf{chrX} & \textbf{chr22 v2} \\
\hline\hline
\texttt{Simple} & 7.7 & 6.3 & 5.5 & 7.3 & 7.7 & 1087.3 & 755.2 & 713.2 & 406.2 & 972.2 & 1010.0 \\
\hline
\texttt{ImpDFS} & 10.0 & 8.3 & 7.2 & 9.6 & 10.6 & 1548.5 & 1054.5 & 1018.4 & 572.8 & 1383.6 & 1424.7 \\
Ratio & 1.30 & 1.31 & 1.29 & 1.30 & 1.38 & 1.42 & 1.40 & 1.43 & 1.41 & 1.42 & 1.41 \\
\hline
\texttt{ImpDS} & 12.5 & 10.3 & 9.0 & 11.7 & 13.4 & 1967.5 & 1327.5 & 1332.8 & 725.7 & 1749.4 & 1792.1 \\
Ratio & 1.63 & 1.62 & 1.64 & 1.59 & 1.73 & 1.81 & 1.76 & 1.87 & 1.79 & 1.80 & 1.77 \\
\hline
\texttt{ImpSB} & 13.0 & 10.8 & 9.5 & 12.1 & 14.0 & 2063.5 & 1386.7 & 1381.0 & 759.3 & 1814.9 & 1864.4 \\
Ratio & 1.69 & 1.71 & 1.72 & 1.65 & 1.82 & 1.90 & 1.84 & 1.94 & 1.87 & 1.87 & 1.85 \\
\hline
\end{tabular}
\end{adjustbox}
\caption{Comparison of peak memory (MB) of the algorithms for batch updates.}
\label{tab:memory_batch}
\end{table}

\begin{table}[ht]
\centering
\begin{adjustbox}{max width=\linewidth}
\begin{tabular}{|l|c|c|c|c|c||c|c|c|c|c||c|}
\hline
 & \multicolumn{5}{c||}{\textbf{Small}} & \multicolumn{5}{c||}{\textbf{Medium}} & \multicolumn{1}{c|}{\textbf{Large}} \\
\hline
\textbf{Dataset} & \textbf{chr11} & \textbf{chr17} & \textbf{chr18} & \textbf{chr22} & \textbf{chrX} & \textbf{chr11} & \textbf{chr17} & \textbf{chr18} & \textbf{chr22} & \textbf{chrX} & \textbf{chr22 v2} \\
\hline\hline
\texttt{BubbleGun} & 167.4 & 113.7 & 109.0 & 85.4 & 149.6 & 3975.8 & 2606.5 & 2408.3 & 1423.1 & 3467.5 & 3612.9 \\
\hline
\texttt{BubbleFinder} & 190.2 & 162.7 & 162.7 & 163.8 & 170.0 & 4892.2 & 3159.6 & 2926.4 & 1680.8 & 4206.9 & 3729.7 \\
Ratio & 1.14 & 1.43 & 1.49 & 1.92 & 1.14 & 1.23 & 1.21 & 1.22 & 1.18 & 1.21 & 1.03 \\
\hline
\texttt{Simple} & 11.1 & 9.8 & 9.0 & 10.8 & 11.2 & 1090.7 & 758.6 & 716.7 & 409.7 & 975.6 & 1013.5 \\
Ratio & 0.07 & 0.09 & 0.08 & 0.13 & 0.07 & 0.27 & 0.29 & 0.30 & 0.29 & 0.28 & 0.28 \\
\hline
\texttt{ImpDFS} & 13.5 & 11.8 & 10.6 & 13.0 & 14.1 & 1552.0 & 1058.0 & 1021.9 & 576.3 & 1387.1 & 1428.2 \\
Ratio & 0.08 & 0.10 & 0.10 & 0.15 & 0.09 & 0.39 & 0.41 & 0.42 & 0.40 & 0.40 & 0.40 \\
\hline
\texttt{ImpDS} & 16.0 & 13.8 & 12.5 & 15.2 & 16.8 & 1971.0 & 1331.0 & 1336.3 & 729.2 & 1752.9 & 1795.6 \\
Ratio & 0.10 & 0.12 & 0.11 & 0.18 & 0.11 & 0.50 & 0.51 & 0.55 & 0.51 & 0.51 & 0.50 \\
\hline
\texttt{ImpSB} & 16.5 & 14.3 & 13.0 & 15.6 & 17.5 & 2067.0 & 1390.2 & 1384.5 & 762.8 & 1818.4 & 1867.9 \\
Ratio & 0.10 & 0.13 & 0.12 & 0.18 & 0.12 & 0.52 & 0.53 & 0.57 & 0.54 & 0.52 & 0.52 \\
\hline
\end{tabular}
\end{adjustbox}
\caption{Comparison of peak memory (MB) of the external tools and our algorithms for batch updates.}
\label{tab:memory_tools_batch}
\end{table}

\begin{table}[ht]
\centering
\resizebox{\textwidth}{!}{%
\begin{tabular}{|l|c|c|c|c|c|c||c|c|c|c|c|c||c|}
\hline
 & \multicolumn{6}{c||}{\textbf{Small}} & \multicolumn{6}{c||}{\textbf{Medium}} & \multicolumn{1}{c|}{\textbf{Large}} \\
\hline
\textbf{Dataset} & \textbf{chr11} & \textbf{chr17} & \textbf{chr18} & \textbf{chr22} & \textbf{chrX} & \textbf{Total} & \textbf{chr11} & \textbf{chr17} & \textbf{chr18} & \textbf{chr22} & \textbf{chrX} & \textbf{Total} & \textbf{chr22 v2} \\
\hline
\multicolumn{14}{|l|}{\textbf{Edge Update}} \\
\hline
Explored & 1.83M & 644{,}405 & 881{,}794 & 156{,}080 & 4.29M & 7.81M & 12.21M & 11.74M & 4.36M & 9.03M & 18.23M & 55.57M & 120.00M \\
\hline
Affected & 11.06M & 8.84M & 18.43M & 2.73M & 29.32M & 70.39M & 778.64B & 336.66B & 274.94B & 111.77B & 523.72B & 2025.73B & 11.12B \\
Ratio & 6.04 & 13.72 & 20.90 & 17.48 & 6.83 & 9.02 & 63{,}759 & 28{,}684 & 63{,}074 & 12{,}382 & 28{,}727 & 36{,}457 & 92.66 \\
\hline
Static ($\sum$ V) & 233.15M & 133.43M & 138.93M & 140.17M & 370.17M & 1.02B & 7756.47B & 3489.51B & 2924.65B & 1051.31B & 6020.35B & 21242.29B & 7749.12B \\
Ratio & 127.25 & 207.07 & 157.56 & 898.09 & 86.27 & 130.15 & 635{,}134 & 297{,}308 & 670{,}951 & 116{,}471 & 330{,}229 & 382{,}293 & 64{,}573 \\
\hline
\multicolumn{14}{|l|}{\textbf{Batch Update}} \\
\hline
Explored & 71{,}869 & 7{,}418 & 9{,}300 & 23{,}657 & 74{,}092 & 186{,}336 & 21.41M & 11.74M & 7.02M & 7.45M & 25.32M & 72.95M & 58.12M \\
\hline
Affected & 126{,}753 & 52{,}141 & 84{,}929 & 125{,}656 & 176{,}930 & 566{,}409 & 310.24M & 215.78M & 168.86M & 103.48M & 216.29M & 1.01B & 975.13M \\
Ratio & 1.76 & 7.03 & 9.13 & 5.31 & 2.39 & 3.04 & 14.49 & 18.38 & 24.04 & 13.88 & 8.54 & 13.91 & 16.78 \\
\hline
Static ($\sum$ V) & 8.37M & 3.70M & 3.60M & 2.12M & 3.47M & 21.26M & 279.24M & 183.05M & 169.46M & 99.75M & 238.52M & 970.03M & 1.23B \\
Ratio & 116.49 & 499.02 & 387.42 & 89.68 & 46.77 & 114.11 & 13.04 & 15.59 & 24.12 & 13.38 & 9.42 & 13.30 & 21.19 \\
\hline
\end{tabular}%
}
\caption{Total vertices processed visiting explored, affected and all vertices, for edge update and batch update models.}
\label{tab:vertex_processed}
\end{table}

\clearpage

\end{document}